\documentclass[aps,prx,reprint,superscriptaddress,longbibliography,nofootinbib,floatfix]{revtex4-2}
\usepackage{amsmath,amssymb}
\usepackage{bm}
\usepackage{graphicx}
\usepackage{booktabs}
\usepackage{microtype}
\usepackage{xcolor}
\definecolor{prxblue}{HTML}{002FA7}
\usepackage[colorlinks=true,linkcolor=prxblue,citecolor=prxblue,urlcolor=prxblue]{hyperref}
\newcommand{\bvec}[1]{\bm{#1}}
\newcommand{\dd}{\mathrm{d}}

\hypersetup{pdftitle={Deep learning Kohn--Sham potentials for spectrally stable electronic structure and response},pdfauthor={Tao Xia and Qiangqiang Gu}}
\begin{document}
\raggedbottom

\title{Deep learning Kohn--Sham potentials for spectrally stable \\ electronic structure and response}

\author{Tao Xia}
\affiliation{School of Artificial Intelligence and Data Science, University of Science and Technology of China, Hefei 230026, China}
\affiliation{Suzhou Institute for Advanced Research, University of Science and Technology of China, Suzhou 215123, China}

\author{Qiangqiang Gu}
\email{guqq@ustc.edu.cn}
\affiliation{School of Artificial Intelligence and Data Science, University of Science and Technology of China, Hefei 230026, China}
\affiliation{Suzhou Institute for Advanced Research, University of Science and Technology of China, Suzhou 215123, China}
\affiliation{Suzhou Big Data \& AI Research and Engineering Center, Suzhou 215123, China}

\begin{abstract}
Machine learning of electronic Hamiltonians commonly relies on $E(3)$-equivariant neural networks to predict Kohn--Sham Hamiltonian matrix elements in localized atomic-orbital bases. However, in nonorthogonal bases, electronic spectra depend jointly on the Hamiltonian matrix $H$ and the overlap matrix $S$. Even sub-meV errors in the predicted elements of $H$ can be dramatically amplified by an ill-conditioned $S$, leading to substantial spectral distortions and spurious in-gap states. Paradoxically, enlarging the orbital basis to improve first-principles accuracy can further exacerbate the ill-conditioning of $S$. Here we introduce DeePTB-V, an equivariant framework that learns the Kohn--Sham potential through atom-centered multipole expansions and charge-conserving long-range electrostatics. We show that this formulation eliminates error amplification due to an ill-conditioned overlap matrix, providing a principled route to spectrally stable electronic structure learning. Trained exclusively on small-cell plane-wave calculations, DeePTB-V transfers across electronic basis sets without retraining, reproduces relativistic topological surface states in $\mathrm{Bi_2Se_3}$, and resolves sub-meV moir\'e flat bands in 2,382-atom twisted bilayer $\mathrm{MoS_2}$. Furthermore, analytic differentiation of the statically learned potential yields accurate electron--phonon couplings and Eliashberg spectra without derivative training labels.
\end{abstract}

\maketitle

\section{Introduction}\label{sec:intro}

Kohn--Sham density functional theory (DFT)\cite{Kohn1965} underpins modern condensed-matter physics and materials chemistry, yet cubic-scaling self-consistent diagonalization confines routine calculations to a few hundred atoms, while quartic-scaling density functional perturbation theory (DFPT)\cite{Baroni2001DFPT,Giustino2017EPI} restricts linear-response electron--phonon studies to small unit cells. Exploiting electronic nearsightedness\cite{Kohn1996,Prodan2005}, equivariant machine-learning surrogates bypass self-consistency for static spectra and lattice responses\cite{Li2024DeepDFPT} at linear inference cost. Because the Kohn--Sham equations admit equivalent formulations through discrete Hamiltonian matrices, electron densities, or real-space effective potentials, the physical quantity chosen as the learning target governs a model's spectral conditioning, basis transferability, and analytic differentiability.

Each representation carries distinct mathematical trade-offs. Atomic-orbital (AO) Hamiltonian networks---including DeepH\cite{Li2022DeepH,Gong2023DeepHE3,Wang2024DeepH2}, DeePTB\cite{Gu2024DeePTB,Zhou2025SLEM}, HamGNN\cite{Zhong2023HamGNN}, QHNet\cite{Yu2023QHNet}, universal Hamiltonian models\cite{Wang2024UMM}, and plane-wave-projected Hamiltonians\cite{Gong2024PW}---regress matrix blocks $H_{i\alpha,j\beta}(\bvec R)$ inside a fixed basis. These approaches have achieved remarkable accuracy and substantial computational efficiency in large-scale electronic structure calculations. In many implementations, however, the learned Hamiltonian representation is closely tied to the choice of atomic-orbital basis, and the number of matrix elements grows quadratically with the number of orbitals per atom. Moreover, linear near-dependencies in diffuse or multi-shell numerical atomic orbital (NAO) sets\cite{Li2016ABACUS,Lin2024NAO} such as triple-zeta double-polarized (TZDP) bases produce ill-conditioned overlaps $S(\bvec k)$ that can amplify unconstrained matrix errors by $1/\lambda_{\min}(S)$ into spurious midgap states. Electron-density learning~\cite{Grisafi2019SALTED,Lewis2021SALTED,Rackers2023Density,Li2026EdenGNN,Jorgensen2022DeepDFT} offers a complementary, basis-independent route to electronic structure prediction. Reconstructing the effective potential from the predicted density, however, requires careful control of long-wavelength charge errors and exchange--correlation sensitivity in low-density regions. Direct real-space potential models bypass density inversion altogether. Recent advances in real-space potential learning, exemplified by DeepH-R\cite{Yuan2026DeepHR} and MLLocP\cite{Xia2026MLLocP}, have demonstrated the advantages of learning the Kohn--Sham potential directly for electronic structure and response calculations. These approaches motivate further exploration of compact atom-centered representations, explicit long-range electrostatics, and the mathematical relationship between potential learning and spectral stability.

Here we introduce DeePTB-V, an atom-centered Kohn--Sham potential operator that learns the continuous single-point effective potential directly in real space. Subtracting an analytic neutral-atom background isolates the smooth self-consistent deformation $\delta V_{\mathrm{scf}}(\bvec r)$, which an $O(3)$-equivariant network expands solely on atomic sites via natural-parity short-range multipoles and charge-conserving long-range electrostatics. Reassembling $\hat H^{\mathrm{KS}}$ with analytic kinetic and scalar- or fully relativistic nonlocal operators decouples neural inference from electronic discretization, yielding condition-number-free spectral stability, cross-basis error cancellation, and exact translational covariance. Across finite-temperature silicon, relativistic band inversion and Dirac surface states in $\mathrm{Bi}_2\mathrm{Se}_3$, 2,382-atom twisted $\mathrm{MoS}_2$ moir\'e flat bands, and full-Brillouin-zone electron--phonon spectra, a single statically trained scalar potential per material unifies basis-independent electronic structure and linear-scaling lattice dynamics.

\section{Results}\label{sec:results}

\subsection{Single-point Kohn--Sham potential operator}\label{sec:framework}

In Kohn--Sham theory, the interacting many-electron problem reduces to independent electrons moving in a single-point real scalar field over $\mathbb{R}^3$, namely the local effective potential $V_{\mathrm{eff}}(\bvec r) = V_{\mathrm{loc}}(\bvec r) + V_{\mathrm{H}}[\rho](\bvec r) + V_{\mathrm{xc}}[\rho](\bvec r)$. For nonmagnetic crystals under fixed norm-conserving pseudopotentials\cite{Kleinman1982KB,Hamann2013ONCV,VanSetten2018PseudoDojo} and semi-local exchange--correlation functionals, pairing this scalar field with the analytic kinetic operator $\hat T$ and Kleinman--Bylander nonlocal projector $\hat V_{\mathrm{NL}}^{\mathrm{SR/FR}}$ determines the complete Hamiltonian, $\hat H^{\mathrm{KS}} = \hat T + \hat V_{\mathrm{NL}}^{\mathrm{SR/FR}} + V_{\mathrm{eff}}(\bvec r)$. Because time-reversal symmetry confines spin--orbit coupling entirely to the two-component nonlocal projector $\hat V_{\mathrm{NL}}^{\mathrm{FR}}$, one spinless scalar field governs both scalar-relativistic (SR) and fully relativistic (FR) electronic structure free of basis, orbital-pair, or spin-block indices (Fig.~1).

Across condensed matter, the local potential separates naturally into two physical scales: an analytic atomic background fixed solely by nuclear positions, and a smooth, nearsighted self-consistent deformation encoding chemical bonding and electronic screening. Assembling a zero-parameter neutral-atom reference $V_{\mathrm{neutral}}(\bvec r)$ from spherical ionic pseudopotentials, neutral Hartree fields, and baseline exchange--correlation potentials removes the steep atomic cores while canceling the $\pm Z_{\mathrm{val}}/r$ Coulomb tails identically outside each atomic sphere (Methods). Subtracting this rigid background isolates the chemically active deformation field $\delta V_{\mathrm{scf}}(\bvec r) = V_{\mathrm{eff}}(\bvec r) - V_{\mathrm{neutral}}(\bvec r)$ (Fig.~1b):
\begin{equation}
  \begin{aligned}
  \hat H^{\mathrm{KS}}
  &= \underbrace{\hat T + \hat V_{\mathrm{NL}}^{\mathrm{SR/FR}} + V_{\mathrm{neutral}}(\bvec r)}_{\hat H_{\mathrm{neutral}}} \\
  &\quad + \delta V_{\mathrm{scf}}(\bvec r).
  \end{aligned}
  \label{eq:hks_decomp}
\end{equation}

Exploiting the smoothness and nearsightedness of $\delta V_{\mathrm{scf}}(\bvec r)$, DeePTB-V expands this deformation directly on atomic centers rather than orbital pairs or spatial probe meshes (Fig.~1a). Around each atom $K$, an $O(3)$-equivariant graph network predicts coefficients $c_{K,lmn}$ on compactly supported orthonormal radial shells and real spherical harmonics $R_{ln}(r)\,Y_{lm}(\hat{\bvec r})$ within cutoff $r_c$. This local expansion is complemented by a global constant gauge $c_0$ and a long-range electrostatic field $\delta V_{\mathrm{LR}}(\bvec r)$ (Methods). Because a real scalar field around a single center carries strictly natural parity $p = (-1)^l$, the per-atom output dimension is invariant to chemical species, orbital basis, and spin--orbit coupling. In the long-range branch, antisymmetrized edge bond fluxes $\tilde J_{KJ} = J_{KJ} - J_{JK} = -\tilde J_{JK}$ enforce exact charge neutrality $\sum_K q_K \equiv 0$, eliminating the $|\bvec G|^{-2}$ monopole divergence while retaining dipolar $\mathcal{O}(|\bvec G|^{-1})$ electrostatics. Together with bounded local neighbor overlap, the orthonormal radial frame converts atomic coefficient errors into pointwise potential bounds that remain uniform with supercell size (Supplementary Note~3).

Once reconstructed in real space, $V_{\mathrm{eff}}(\bvec r) = V_{\mathrm{neutral}}(\bvec r) + \delta V_{\mathrm{scf}}(\bvec r)$ decouples neural inference from electronic discretization (Fig.~1b). Analytic spherical-Bessel transforms feed plane-wave (PW) solvers without spatial resampling, whereas positive real-space quadrature with analytic constant-gauge separation ($c_0 S_{\mathrm{ref}}$) using the exact overlap $S_{\mathrm{ref}}$ projects the same potential onto any AO basis. Because a scalar potential acts multiplicatively on wavefunctions ($\psi \mapsto V_{\mathrm{eff}}\psi$) rather than injecting unconstrained off-diagonal matrix noise, potential errors contract across the near-nullspace of nonorthogonal overlaps $S_{\mathrm{ref}}$ (Fig.~1c). Comparing predicted and reference potentials on the same fixed $\hat T + \hat V_{\mathrm{NL}}$, exact metric $S_{\mathrm{ref}}$, and positive quadrature mesh obeying $(1-\eta)S_{\mathrm{ref}} \preceq S_{\mathrm{quad}} \preceq (1+\eta)S_{\mathrm{ref}}$, separating any centered constant offset $\Delta c_0 \in [\inf_\Omega \Delta V, \sup_\Omega \Delta V]$ analytically (such as a positive-weight cell average) guarantees that every energy gap, splitting, or eigenvalue difference obeys the variational oscillation bound (Supplementary Note~1)
\begin{equation}
  \bigl|\Delta(\varepsilon_m - \varepsilon_n)\bigr| \le (1 + \eta)\,\operatorname{osc}(\Delta V),
  \label{eq:thm1}
\end{equation}
where $\operatorname{osc}(\Delta V) = \sup_{\bvec r}\Delta V(\bvec r) - \inf_{\bvec r}\Delta V(\bvec r)$ is gauge-invariant and independent of the overlap condition number $\kappa(S) = \lambda_{\max}(S)/\lambda_{\min}(S)$. Unconstrained matrix perturbations, by contrast, can grow as $\|\Delta H\|_2/\lambda_{\min}(S) = \mathcal{O}(\kappa(S))$. Multiplicative potential projection therefore eliminates inverse-overlap amplification under controlled quadrature while preserving exact Kramers degeneracy through time-reversal commutation.

Driving multiple electronic discretizations from one shared potential also correlates spectral errors across bases and across the Brillouin zone (Supplementary Note~2). Integrating the Hellmann--Feynman homotopy $\hat V_\tau = \hat V^{\mathrm{ref}} + \tau\Delta\hat V$ expresses the eigenvalue discrepancy between bases $B_1$ and $B_2$ as an exact cross-density integral,
\begin{equation}
  \begin{aligned}
  \Delta\varepsilon_n^{(B_1)} - \Delta\varepsilon_n^{(B_2)}
  &= \int_\Omega \bigl(\bar\rho_n^{(B_1)}(\bvec r) - \bar\rho_n^{(B_2)}(\bvec r)\bigr) \\
  &\qquad \times \delta V(\bvec r)\,\dd\bvec r,
  \end{aligned}
  \label{eq:thm2a}
\end{equation}
where $\bar\rho_n^{(B)}$ is the path-averaged orbital density and $\delta V = \Delta V - \Delta c_0$. Because norm-conserving valence wavefunctions peak in the smooth bonding and interstitial regions rather than at the sharp ionic cores where potential residuals concentrate, closely matched orbital densities drive strong cross-basis error cancellation. For a band manifold $\mathcal M$ separated from neighboring bands by an isolation gap $\Delta_{\mathrm{iso}}^{\mathrm{ref}} > \tfrac{1}{2}\operatorname{osc}(\Delta V)$, the Davis--Kahan $\sin\Theta$ theorem\cite{Yu2015DavisKahan} bounds wavefunction-subspace rotation by $\tfrac{1}{2}\operatorname{osc}(\Delta V)/[\Delta_{\mathrm{iso}}^{\mathrm{ref}} - \tfrac{1}{2}\operatorname{osc}(\Delta V)]$, protecting real-space localization and spin observables. Applying Eq.~\eqref{eq:thm2a} across states within $\mathcal M$ further bounds its bandwidth error by the manifold's orbital-density diameter $D_0$,
\begin{equation}
  \begin{aligned}
  |W - W^{\mathrm{ref}}| &\le \frac{1}{2}\,D_0\,\operatorname{osc}(\Delta V), \\
  D_0 &:= \sup_{a,\bvec k,\, b,\bvec k' \in \mathcal M} \|\bar\rho_{a,\bvec k} - \bar\rho_{b,\bvec k'}\|_{L^1(\Omega)}.
  \end{aligned}
  \label{eq:thm2b}
\end{equation}
As decreasing twist angle locks moir\'e Bloch states onto a common stacking envelope, $D_0$ contracts alongside $W$, preserving narrow flat-band dispersions even when full-cell potential errors remain at the millielectronvolt scale.

Finally, anchoring the multipole basis to moving atomic coordinates endows the potential operator with continuous translational covariance. For any network weights, regardless of training accuracy, rigid crystal translation obeys an exact operator Ward identity---the acoustic sum rule $\sum_I \partial_{I\alpha}\hat H^{\mathrm{KS}} = -(\mathrm{i}/\hbar)[\hat p_\alpha,\hat H^{\mathrm{KS}}]$ (Methods and Supplementary Note~5). Combined with reverse-mode coordinate differentiation via singularity-free $SO(3)$ bond torques, this expansion yields all $3N_{\mathrm{atom}}$ atomic deformation potentials in a single linear-scaling pass, giving direct access to first-principles electron--phonon couplings from statically trained potentials (Fig.~1b).

\begin{figure*}[t]
  \centering
  \includegraphics[width=\textwidth]{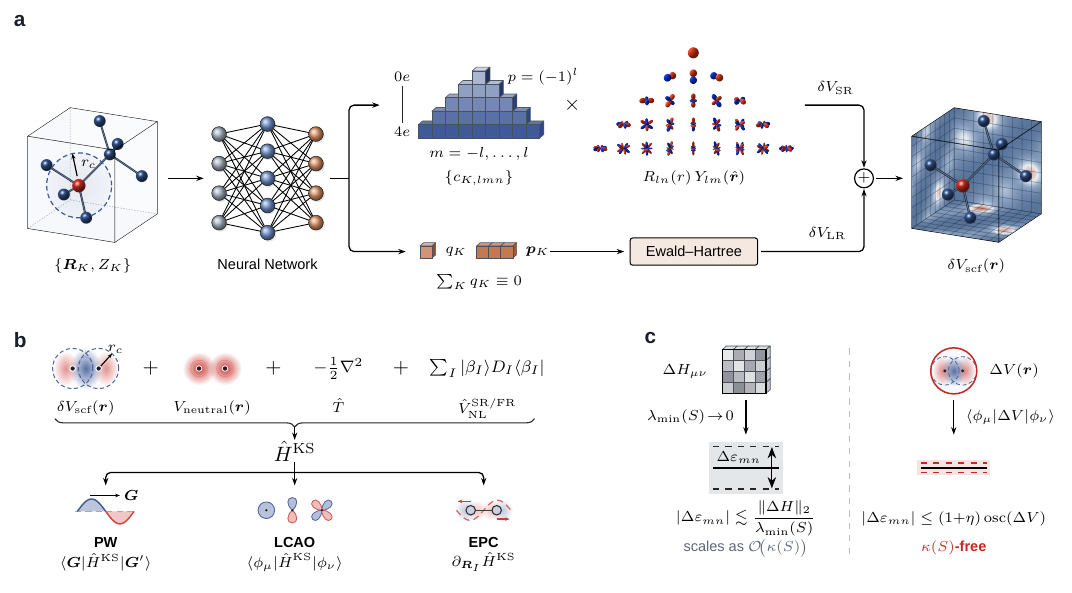}
  \caption{\textbf{Single-point Kohn--Sham potential operator and variational spectral stability.}
  \textbf{a}, Atomic-node potential architecture: an $O(3)$-equivariant neural network maps atomic coordinates and species $\{\bvec R_K, Z_K\}$ within cutoff $r_c$ into parallel short-range and long-range branches---natural-parity multipole coefficients $\{c_{K,lmn}\}$ ($p=(-1)^l$) contracted with orthonormal radial--spherical functions $R_{ln}(r)\,Y_{lm}(\hat{\bvec r})$ ($\delta V_{\mathrm{SR}}$), and charge-conserving monopoles and dipoles $\{q_K, \bvec p_K\}$ ($\sum_K q_K \equiv 0$) evaluated through an Ewald--Hartree operator ($\delta V_{\mathrm{LR}}$)---summing (up to the arbitrary constant gauge $c_0$) into the continuous real-space deformation potential $\delta V_{\mathrm{scf}}(\bvec r)$.
  \textbf{b}, Kohn--Sham operator assembly and basis-independent projection: adding the smooth local deformation $\delta V_{\mathrm{scf}}(\bvec r)$ to the analytic neutral-atom background $V_{\mathrm{neutral}}(\bvec r)$, kinetic energy $\hat T = -\tfrac{1}{2}\nabla^2$, and scalar- or fully relativistic nonlocal projector $\hat V_{\mathrm{NL}}^{\mathrm{SR/FR}} = \sum_I |\beta_I\rangle D_I \langle\beta_I|$ assembles $\hat H^{\mathrm{KS}}$ for direct plane-wave (PW, $\langle\bvec G|\hat H^{\mathrm{KS}}|\bvec G'\rangle$) and localized atomic-orbital (LCAO, $\langle\phi_\mu|\hat H^{\mathrm{KS}}|\phi_\nu\rangle$) projection as well as single-pass analytic electron--phonon coupling (EPC, $\partial_{\bvec R_I}\hat H^{\mathrm{KS}}$).
  \textbf{c}, Variational spectral stability: unconstrained AO matrix perturbations $\Delta H_{\mu\nu}$ (left) can be amplified by $1/\lambda_{\min}(S)$ as overlap conditioning degrades, whereas multiplicative scalar potential errors $\Delta V(\bvec r)$ (right) obey a condition-number-free eigenvalue-difference bound $|\Delta\varepsilon_{mn}| \le (1+\eta)\operatorname{osc}(\Delta V)$ with $\Delta\varepsilon_{mn} := \Delta(\varepsilon_m - \varepsilon_n)$.}
  \label{fig:framework}
\end{figure*}

\subsection{Variational stability and cross-basis transfer in silicon}\label{sec:silicon}

Bulk silicon provides a controlled test of whether a multiplicative scalar potential prevents spectral error amplification as nonorthogonal atomic-orbital bases approach completeness (Fig.~2a). Sweeping silicon AO sets from compact single-zeta polarized (SZP, $\kappa(S) = 13.9$) through double-zeta polarized (DZP, $2.4\times 10^3$) and TZDP ($1.0\times 10^4$) to diffuse multi-shell bases ($\kappa(S) = 10^6\text{--}10^7$, and up to $9.35\times 10^9$ in Supplementary Table~S2), an unconstrained $1\text{ meV}$ matrix perturbation $\|\Delta H\|_2$ aligned with the minimum-overlap mode drives linear $\kappa(S)$ divergence in spectral error, from $5.04\text{ meV}$ in SZP to $1.50\text{ eV}$ in TZDP and $270\text{ eV}$ at $\kappa(S) = 6.67\times 10^6$. By contrast, under $\operatorname{osc}(\Delta V) = 2\text{ meV}$, DeePTB-V spectral-difference errors stay flat at $0.23\text{--}0.24\text{ meV}$ across all plotted bases (and $\le 0.32\text{ meV}$ even under adversarial potential profiles across all $16$ bases up to $\kappa(S) = 9.35\times 10^9$, with $\eta \le 2.1\times 10^{-3}$), well within $(1+\eta)\operatorname{osc}(\Delta V)$.

Trained on compact supercells up to $64$ atoms, a single model transfers without retraining to a held-out $300\text{ K}$, 216-atom disordered supercell across plane-wave DFT (DFT-PW), TZDP, DZP, and SZP (Fig.~2b,c and Supplementary Table~S4). Across all four discretizations, it reproduces occupied bands within $0.36\text{ meV}$, valence-band-maximum (VBM) frontier states within $0.27\text{--}0.29\text{ meV}$, and the indirect gap within $-0.05\text{ to }-0.01\text{ meV}$ with zero level inversions. Although intrinsic basis-set differences span $534\text{ meV}$ between TZDP and SZP, the four predicted gap errors agree within $0.04\text{ meV}$ (Fig.~2b). Direct cross-density evaluation confirms the cancellation identity in Eq.~\eqref{eq:thm2a} (Supplementary Table~S3): because norm-conserving valence states peak beyond the sharp ionic cores ($\operatorname{osc}(\Delta V) \approx 726\text{--}754\text{ meV}$), cross-basis shifts across the four highest valence bands collapse to $0.08\text{--}0.18\text{ meV}$ in $\mathrm{Si}_{216}$.

Controlled ablations on disordered $\mathrm{Si}_{32}$ in ill-conditioned TZDP ($\lambda_{\min}(S) = 3.0\times 10^{-4}$) confirm the role of scale separation and operator invariants (Supplementary Fig.~S1 and Supplementary Tables~S1 and S4). Under a matched budget of 10,000 optimization steps, full DeePTB-V reaches sub-millielectronvolt occupied and frontier accuracy by $N = 100$ frames ($0.27$ and $0.72\text{ meV}$) and tightens to $0.18\text{ meV}$ (occupied), $0.57\text{ meV}$ (frontier), and $0.81\text{ meV}$ (gap) at $N = 400$ with zero inversions. Omitting the neutral-atom reference nearly doubles occupied-band errors ($0.35\text{ meV}$ at $N = 400$). Under the same training budget, DeePTB-V reduces the occupied-band MAE, frontier-state MAE, and band-gap error by factors of $7.3$, $3.9$, and $3.6$, respectively, relative to the direct AO-matrix regression baseline ($1.34$, $2.20$, and $2.94\text{ meV}$ at $N = 400$). Across $N = 25\text{--}200$, the direct regression baseline exhibits $36$ level inversions, whereas DeePTB-V exhibits none. Throughout training, bond-flux charge neutrality, spinor Kramers degeneracy, and constant-gauge invariance of energy differences hold strictly by construction (Supplementary Fig.~S1b and Supplementary Table~S1).

\begin{figure*}[t]
  \centering
  \includegraphics[width=\textwidth]{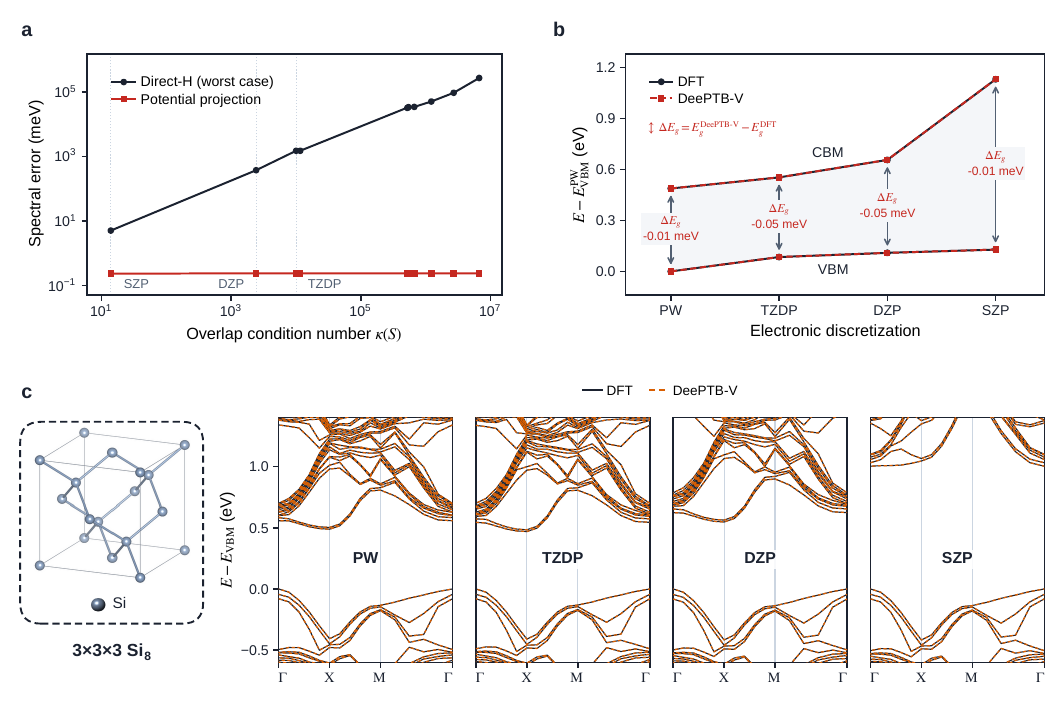}
  \caption{\textbf{Variational spectral stability and cross-basis silicon generalization.}
  \textbf{a}, Spectral error amplification across atomic-orbital bases with overlap condition numbers $\kappa(S)$ up to $10^7$, comparing a worst-case Hamiltonian matrix perturbation ($\|\Delta H\|_2 = 1\text{ meV}$) aligned with the minimum-eigenvalue eigenvector of $S$ and a projected potential perturbation ($\operatorname{osc}(\Delta V) = 2\text{ meV}$).
  \textbf{b}, Valence-band maximum (VBM) and conduction-band minimum (CBM) band edges of held-out $300\text{ K}$ $\mathrm{Si}_{216}$ across PW, TZDP, DZP, and SZP relative to $E_{\mathrm{VBM}}^{\mathrm{PW}}$, with vertical arrows annotating consistent sub-millielectronvolt gap errors ($\Delta E_g = -0.05\text{ to }-0.01\text{ meV}$) despite a $534\text{ meV}$ intrinsic basis-set spread.
  \textbf{c}, Conventional 8-atom silicon crystal unit cell ($3\times 3\times 3\,\mathrm{Si}_8$, 216 atoms at $300\text{ K}$) and single-model band extrapolation without retraining across PW, TZDP, DZP, and SZP comparing DFT (solid black) with DeePTB-V (dashed orange).}
  \label{fig:silicon}
\end{figure*}

\subsection{Relativistic spin--orbit topology in \texorpdfstring{$\mathrm{Bi}_2\mathrm{Se}_3$}{Bi2Se3}}\label{sec:bi2se3}

Topological band inversion in $\mathrm{Bi}_2\mathrm{Se}_3$\cite{Zhang2009Bi2Se3} tests whether one spinless scalar potential reproduces relativistic electronic structure when paired with the analytic two-component nonlocal projector $\hat V_{\mathrm{NL}}^{\mathrm{FR}}$, without learned spin parameters. At the unstrained ($0\%$) PBE lattice---which omits van der Waals attraction and therefore overestimates the interlayer $c$ spacing by $\sim 5\%$, leaving the crystal just on the trivial side ($\nu_0 = 0$)---replacing $\hat V_{\mathrm{NL}}^{\mathrm{SR}}$ with $\hat V_{\mathrm{NL}}^{\mathrm{FR}}$ collapses the $\Gamma$-point gap from $542\text{ meV}$ to the near-critical $21.0\text{ meV}$ in close agreement with DFT-PW ($22.4\text{ meV}$, Fig.~3a). Across $17$ $c$-axis strains ($-6\%$ to $+6\%$) in bulk $\mathrm{Bi}_2\mathrm{Se}_3$, the same compact-cell scalar potential inside a PW solver reproduces all $17$ Fu--Kane $\mathbb Z_2$ invariants\cite{Fu2007Z2} ($\nu_0 = 1 \to 0$) identically to DFT-PW, matching the critical transition strain ($\epsilon_c = -0.82\%$ vs $-0.91\%$), the inverted experimental-lattice phase at $-5.0\%$ ($m_\Gamma = -107.4$ vs $-116.8\text{ meV}$, $\nu_0 = 1$), and the signed parity mass $m_\Gamma = E_{\Gamma,+} - E_{\Gamma,-}$ with $0.86\text{--}4.13\text{ meV}$ VBM-frontier error (Fig.~3b and Supplementary Table~S5). Projecting the same potential onto TZDP preserves exact Kramers degeneracy, yet finite-basis truncation shifts the critical strain to $\epsilon_c = -4.97\%$, highlighting the advantage of basis-independent PW evaluation near topological phase boundaries.

Across unstrained ($0\%$) thin-film slabs ($1\text{--}6$ quintuple layers, QL)\cite{Zhang2010Bi2Se3}, DeePTB-V-PW tracks the quantum-confinement gap decay toward the $0\%$ bulk limit ($\lambda = 4.04\text{ QL}$) with $1.29\text{--}3.80\text{ meV}$ occupied-band error and $0.5\text{--}2.0\text{ meV}$ gap agreement (Fig.~3c and Supplementary Table~S5). At the doubly held-out $-5.0\%$ experimental lattice spacing ($\nu_0 = 1$), 6-QL PW evaluation closes the surface-state hybridization gap into a sharp Dirac cone matching DFT-PW within $-0.26\text{ meV}$ ($1.08$ vs $1.34\text{ meV}$, Fig.~3d; $6.20\text{ meV}$ occupied-band error and $4.45\text{ meV}$ frontier-occupied error). Direct $100\text{ Ry}$ wavefunctions reproduce outer-layer surface localization ($|\psi(z)|^2$ cosine similarity $0.997\text{--}1.000$; spinor overlaps $0.992\text{--}0.999$, Fig.~3e) and helical spin--momentum locking, $(\hat{\bvec k}\times\langle\bvec\sigma\rangle)_z/|\langle\bvec\sigma_{xy}\rangle| = \mp 0.9996$, aligned to DFT-PW within $\cos\theta_{\mathrm{DFT}} > 0.9999$ (Fig.~3f).

\begin{figure*}[t]
  \centering
  \includegraphics[width=\textwidth]{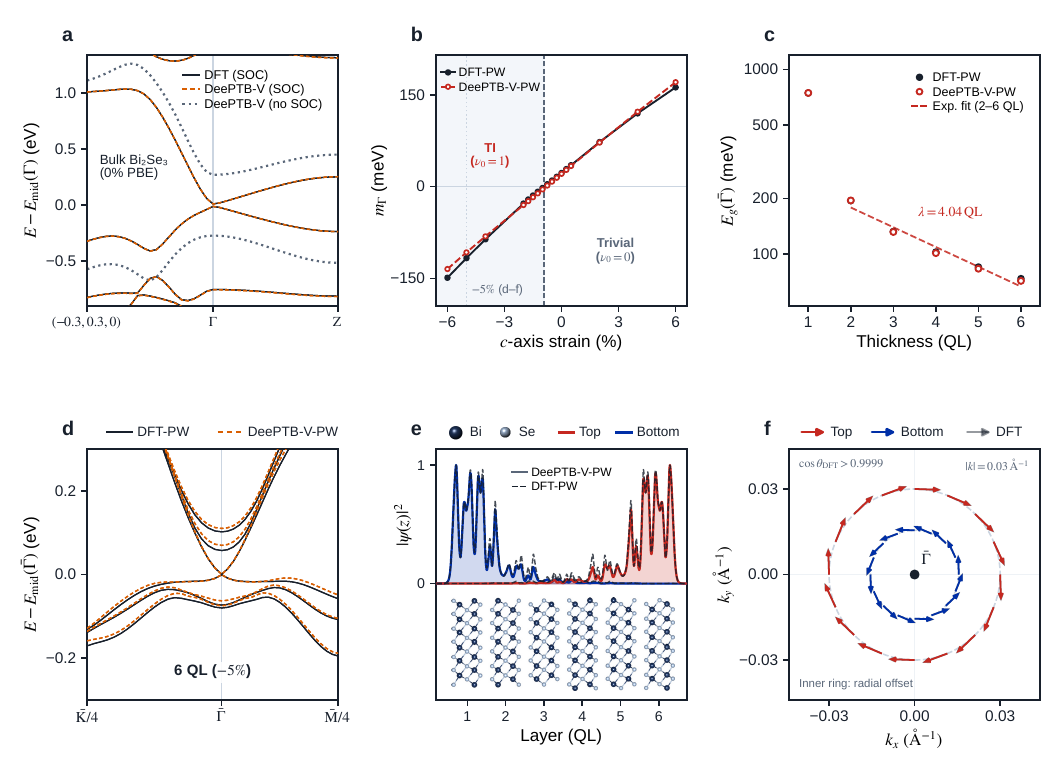}
  \caption{\textbf{Relativistic spin--orbit topology and Dirac surface states in $\mathrm{Bi}_2\mathrm{Se}_3$.}
  \textbf{a}, Relativistic $\Gamma$-point gap collapse ($542 \to 21.0\text{ meV}$, DFT-PW $22.4\text{ meV}$) in unstrained ($0\%$ PBE, near-critical $\nu_0 = 0$) bulk $\mathrm{Bi}_2\mathrm{Se}_3$ induced purely by the analytic relativistic projector $\hat V_{\mathrm{NL}}^{\mathrm{FR}}$, comparing DFT (SOC), DeePTB-V (SOC), and scalar-relativistic DeePTB-V (no SOC) from one spinless potential model.
  \textbf{b}, Bulk $c$-axis strain dependence ($17$ strains, $-6\%$ to $+6\%$) of the Fu--Kane parity mass $m_\Gamma(\epsilon) = E_{\Gamma,+} - E_{\Gamma,-}$ and $\mathbb Z_2$ invariant (shaded TI phase $\nu_0 = 1$ vs unshaded trivial phase $\nu_0 = 0$), matching DFT-PW critical strain ($\epsilon_c = -0.82\%$ vs $-0.91\%$) and $-5.0\%$ experimental-lattice inverted phase (dashed marker linking to \textbf{d--f}).
  \textbf{c}, Unstrained ($0\%$) thin-film quantum-confinement gap decay across $1\text{--}6\text{ QL}$ in $100\text{ Ry}$ PW toward the $0\%$ bulk limit with exponential decay length $\lambda = 4.04\text{ QL}$ over $2\text{--}6\text{ QL}$ ($1\text{--}10\text{ QL}$ TZDP in Supplementary Table~S5).
  \textbf{d}, Doubly held-out 6-QL ($-5.0\%$, $\nu_0 = 1$) topological Dirac cone comparing DFT-PW ($1.34\text{ meV}$ gap) and DeePTB-V-PW ($1.08\text{ meV}$ gap).
  \textbf{e}, Horizontal 6-QL atomic slab beneath planar-averaged surface-state densities $|\psi(z)|^2$ (900-point grid; DeePTB-V-PW shaded vs DFT-PW dashed, cosine similarity $0.997\text{--}1.000$) localized in the outer two quintuple layers.
  \textbf{f}, Opposite-surface helical spin--momentum locking ($\mp 0.9996$, $\cos\theta_{\mathrm{DFT}} > 0.9999$) on the $|\bvec k| = 0.03\,\text{\AA}^{-1}$ ring overlaid with gray DFT-PW reference arrows (inner ring radially offset for clarity).}
  \label{fig:bi2se3}
\end{figure*}

\subsection{Moir\'e flat-band collapse in twisted bilayer \texorpdfstring{$\mathrm{MoS}_2$}{MoS2}}\label{sec:tmos2}

Small-angle antiparallel ($2H$-stacked) twisted bilayer $\mathrm{MoS}_2$ ($\mathrm{t\text{-}MoS}_2$) tests whether a spinless scalar potential learned on small untwisted cells extrapolates across long-range moir\'e corrugation and spin--orbit coupling over thousands of atoms (Fig.~4a)\cite{Xiao2012MoS2,Naik2018Moire}. Trained exclusively on monolayer and untwisted bilayer cells ($N_{\mathrm{atom}} \le 54$), one model transfers without retraining in a 9-Bohr TZDP basis to strictly held-out $21.79^\circ$ (42-atom) and $13.17^\circ$ (114-atom) moir\'e cells and a 108-atom nanobubble. Against $100\text{ Ry}$ DFT-PW, it reproduces frontier valence bands within $2.29\text{--}2.88\text{ meV}$, band gaps within $+2.85\text{ to }+4.93\text{ meV}$, and $K_m$-valley spin--orbit splittings within $0.03\text{ meV}$ ($1.39$ vs $1.42\text{ meV}$ at $13.17^\circ$, Fig.~4b and Supplementary Table~S6).

Projecting the same continuous potential onto a compact 7-Bohr TZDP basis extends the twist-angle sweep to $2.88^\circ$ (2,382 atoms, 139,744 orbitals, Fig.~4c--f). From $21.79^\circ$ down to $2.88^\circ$, the top valence bandwidth crosses over from $\propto \theta^2$ kinetic scaling into an isolated flat-band regime ($\theta \lesssim 5.0^\circ$), collapsing nearly three orders of magnitude from $609\text{ meV}$ to $0.72\text{ meV}$ as the isolation gap opens to $46.1\text{ meV}$ ($\Delta_{\mathrm{iso}}/W = 64$, Fig.~4c,d). Interlayer corrugation traps the flat band on compressed $2H$ stacking domains ($80.0\%$ Mo weight vs $0.66\%$ in $\mathrm{B}^{\mathrm{S/S}}$, Fig.~4e,f), while diagonalizing the gauge-invariant overlap-projected spin matrix $\Sigma_z$ confirms exact time-reversal degeneracy and conserved out-of-plane spin quantization ($\mathrm{eig}(\Sigma_z) = \pm 0.9964$) across the nearly spin-degenerate $\Gamma$-derived flat-band doublet.

Independent convergence checks over Brillouin-zone sampling, orbital cutoff radius, interlayer spacing, and model initialization confirm that the sub-millielectronvolt flat band and $2H$ localization are robust ($0.53 \pm 0.29\text{ meV}$ bandwidth and $81.7 \pm 3.6\%$ $2H$ weight across three seeds at $2.88^\circ$, Supplementary Table~S6). Direct cross-density evaluation further verifies Eq.~\eqref{eq:thm2b}: at $13.17^\circ$, the top moir\'e doublet shows a $1.73\times$ smaller Mo-$3d$ orbital-density diameter ($D_{0,3d} = 0.716$ vs $1.241$) and a $1.56\times$ smaller dispersion error ($1.01$ vs $1.58\text{ meV}$) than deeper valence bands, and $D_{0,3d}$ in 7-Bohr DZP contracts nearly twofold from $13.17^\circ$ to $3.89^\circ$ ($0.710 \to 0.384$), progressively tightening the bandwidth bound alongside flat-band collapse.

\begin{figure*}[t]
  \centering
  \includegraphics[width=\textwidth]{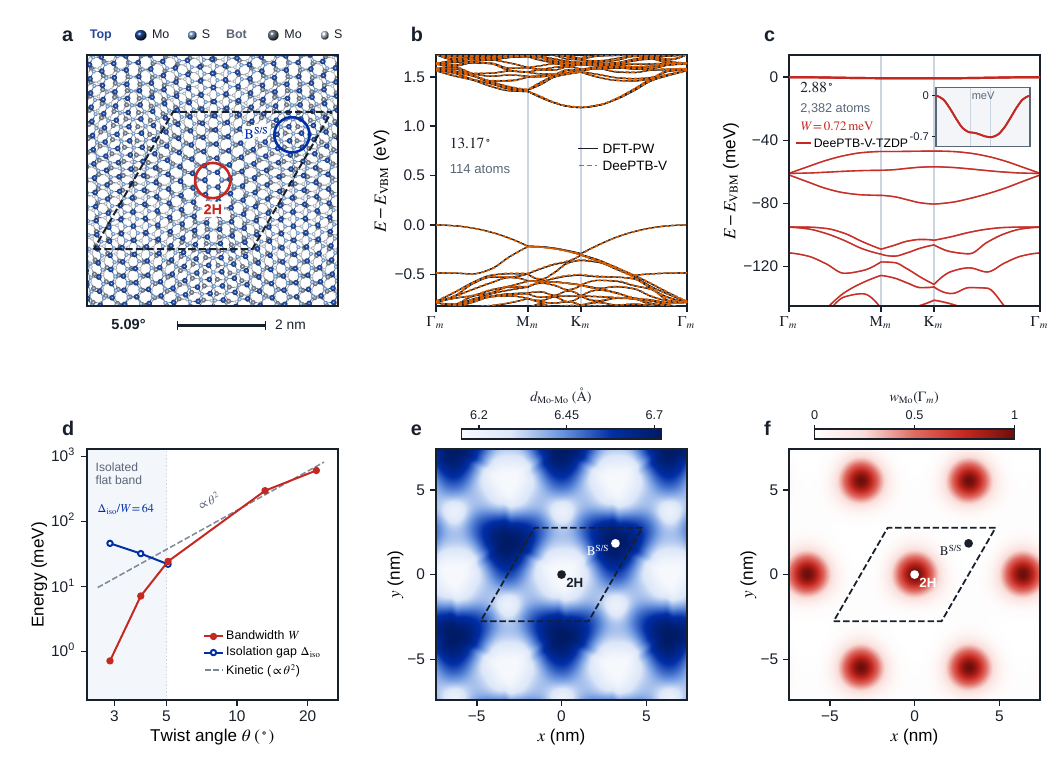}
  \caption{\textbf{Moir\'e flat-band collapse and spatial localization in twisted bilayer $\mathrm{MoS}_2$.}
  \textbf{a}, Top-view atomic structure of $5.09^\circ$ antiparallel ($2H$-stacked) twisted bilayer $\mathrm{MoS}_2$, showing the moir\'e unit-cell rhombus, $2H$ and $\mathrm{B}^{\mathrm{S/S}}$ stacking domains, and $2\text{ nm}$ scale bar.
  \textbf{b}, Held-out $13.17^\circ$ (114-atom) electronic bands comparing 9-Bohr DeePTB-V-TZDP against $100\text{ Ry}$ DFT-PW (piecewise PCHIP guide curves through computed $\bvec k$-points).
  \textbf{c}, $2.88^\circ$ (2,382-atom) valence manifold (DeePTB-V-TZDP) showing the isolated $0.72\text{ meV}$ ultra-flat doublet and zoomed $\text{meV}$-scale dispersion inset (16 computed $\bvec k$-points connected by piecewise PCHIP guide curves).
  \textbf{d}, Twist-angle crossover (DeePTB-V-TZDP) from large-angle kinetic scaling ($\propto \theta^2$, gray dashed) into the shaded isolated flat-band regime ($\theta \lesssim 5.0^\circ$), contrasting bandwidth collapse $W(\theta)$ against the opening isolation gap $\Delta_{\mathrm{iso}}(\theta)$ ($\Delta_{\mathrm{iso}}/W = 64$ at $2.88^\circ$; three-seed uncertainty and DZP comparisons in Supplementary Table~S6).
  \textbf{e}, Real-space interlayer corrugation $d_{\mathrm{Mo\text{-}Mo}}(x,y)$ at $2.88^\circ$.
  \textbf{f}, Normalized Mo-projected flat-band weight $w_{\mathrm{Mo}}(\Gamma_m)$ at $2.88^\circ$, localized sharply on compressed $2H$ stacking domains.}
  \label{fig:tmos2}
\end{figure*}

\subsection{Analytic electron--phonon coupling and Eliashberg spectra}\label{sec:epc}

First-principles electron--phonon coupling (EPC)\cite{Baroni2001DFPT,Giustino2017EPI} enters through the linear potential response $\partial_{Q_\nu} V_{\mathrm{eff}}(\bvec r)$ along normal modes $Q_\nu$, whose self-consistent DFPT evaluation scales as $\mathcal{O}(N_{\mathrm{atom}}^4)$\cite{Li2024DeepDFPT}. Because DeePTB-V anchors its continuous potential on atomic coordinates, combining analytic ionic and nonlocal derivatives $\partial_{Q_\nu}(V_{\mathrm{neutral}} + \hat V_{\mathrm{NL}})$ with reverse-mode differentiation via singularity-free $SO(3)$ bond torques yields all $3N_{\mathrm{atom}}$ atomic deformation potentials simultaneously at equilibrium without finite-difference displacements (Methods). From 2-atom silicon to 2,382-atom $2.88^\circ$ $\mathrm{t\text{-}MoS}_2$, simultaneous differentiation scales linearly at $2.3\text{--}2.8\times$ the cost of a single forward pass ($202.5\text{ ms}$ at 2,382 atoms on a single NVIDIA A800 GPU) while strictly obeying the operator acoustic sum rule (Supplementary Fig.~S2a and Supplementary Table~S8).

Probing exact equilibrium derivatives also uncovers a general near-singular Jacobian amplification in separable equivariant tensor networks on high-symmetry crystals ($T_d$ silicon, $D_{3h}$ $1H$-$\mathrm{MoS}_2$). When point symmetry forces $l \ge 1$ features to vanish identically at equilibrium, standard small variance floors ($\epsilon_{\mathrm{ten}} = 10^{-5}$) compound across $N_L$ layers into an $\epsilon_{\mathrm{ten}}^{-N_L/2}$ Jacobian blow-up ($10^{10}\text{--}10^{14}\text{ meV/\AA}$). Setting $\epsilon_{\mathrm{ten}} = 1.0$ eliminates this amplification cleanly while preserving static spectral accuracy, providing a robust default for simultaneous static and linear-response modeling (Supplementary Note~4, Supplementary Fig.~S2b, and Supplementary Table~S7).

Evaluated at equilibrium from the exact same statically trained silicon checkpoint used in Fig.~2 without derivative labels, analytic DeePTB-V reproduces full-zone plane-wave DFPT in bulk silicon (Fig.~5a--c and Supplementary Table~S7). Wigner--Seitz Bloch folding of one $4\times 4\times 4$ supercell pass matches all $64$ commensurate DFPT deformation potentials to $1.23\%$ relative RMSE ($R^2 = 0.99985$ vs $4.54\%$ unscreened rigid-ion control) and reduces VBM-to-VBM EPC error along $\Gamma\text{--}\mathrm{X}\text{--}\mathrm{W}\text{--}\mathrm{K}\text{--}\Gamma\text{--}\mathrm{L}$ from $14.8\%$ to $0.53\%$ (Fig.~5a). Under rigid-band hole doping ($E_{\mathrm{F}} = E_{\mathrm{VBM}} - 0.80\text{ eV}$), full-zone phonon linewidths agree within $1.45\%$ ($R^2 = 0.9998$ vs $19.8\%$ rigid-ion, Fig.~5b), recovering the Eliashberg spectrum $\alpha^2 F(\omega)$ and $\lambda = 0.491$ versus $0.488$ in DFPT ($+0.6\%$ vs $+15.3\%$ rigid-ion, Fig.~5c).

The same differentiation extends directly to relativistic spin--orbit crystals from the single $\mathrm{MoS}_2$ model of Fig.~4 without spin-dependent response labels (Fig.~5d--f). On monolayer $1H$-$\mathrm{MoS}_2$ under matched 3D-periodic boundary conditions ($c = 22.0\text{ \AA}$), a single $4\times 4\times 1$ equilibrium pass matches relativistic DFPT deformation potentials within $2.6\%$, reproducing $K$-valley EPC dispersions to $1.28\%$ ($17.6\%$ rigid-ion, Fig.~5d), rigid-band hole-doped phonon linewidths within $4.37\%$ ($15.5\%$ rigid-ion, Fig.~5e), $\lambda = 0.574$ versus $0.576$ ($-0.4\%$ vs $+10.0\%$ rigid-ion, Fig.~5f), and $A_1'$ breathing-mode modulation of $K$-valley spin--orbit splittings within $+3.1\%$ (valence) and $-1.5\%$ (conduction, Fig.~5e inset). Applied to 762-atom $5.09^\circ$ and 2,382-atom $2.88^\circ$ $\mathrm{t\text{-}MoS}_2$, the same model resolves coherent interlayer breathing modulation of the flat-band width ($-3.3$ and $+0.80\text{ meV/\AA}$) and isolation gap ($-45.2$ and $-71.8\text{ meV/\AA}$, $R^2 \ge 0.994$, Supplementary Fig.~S2d and Supplementary Table~S6), bringing quantitative linear response to moir\'e scales far beyond conventional DFPT.

\begin{figure*}[t]
  \centering
  \includegraphics[width=\textwidth]{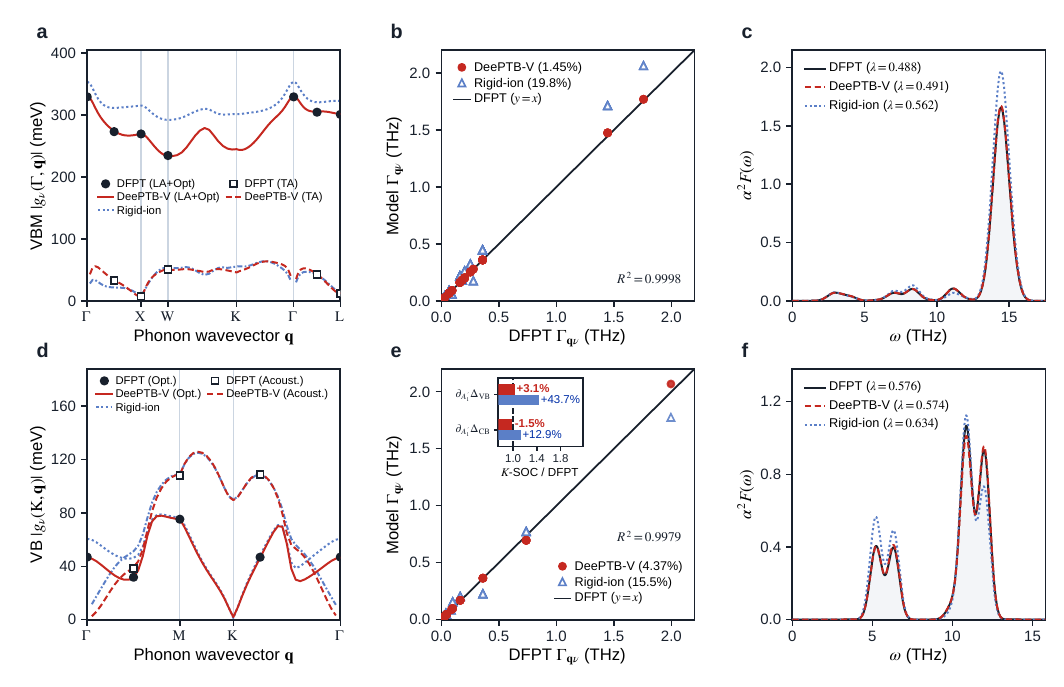}
  \caption{\textbf{First-principles electron--phonon coupling, phonon linewidths, and Eliashberg spectra from equilibrium potential differentiation.}
  Single-pass equilibrium ($\epsilon_{\mathrm{ten}}=1.0$) analytic DeePTB-V responses from the same statically trained models of Figs.~2 and 4 compared against plane-wave DFPT and the unscreened rigid-ion control ($\partial_Q V_{\mathrm{neutral}} + \partial_Q \hat V_{\mathrm{NL}}$) using shared ground-state wavefunctions and phonon modes.
  \textbf{a}, Continuous $\Gamma\text{--}\mathrm{X}\text{--}\mathrm{W}\text{--}\mathrm{K}\text{--}\Gamma\text{--}\mathrm{L}$ VBM-to-VBM coupling $|g_\nu(\Gamma,\bvec q)|$ in bulk silicon for the longitudinal-acoustic/optical ($\mathrm{LA+Opt}$) and transverse-acoustic ($\mathrm{TA}$) manifolds against seven commensurate $4\times 4\times 4$ DFPT points (EPC error $0.53\%$).
  \textbf{b}, Full-zone phonon linewidth (FWHM) $\Gamma_{\bvec q\nu}$ parity for hole-doped silicon ($E_{\mathrm{F}} = E_{\mathrm{VBM}} - 0.80\text{ eV}$).
  \textbf{c}, Hole-doped silicon Eliashberg spectral function $\alpha^2 F(\omega)$ and total coupling constant $\lambda$.
  \textbf{d}, Continuous $\Gamma\text{--}\mathrm{M}\text{--}\mathrm{K}\text{--}\Gamma$ relativistic valence-doublet coupling $|g_\nu(\mathrm{K},\bvec q)|$ in monolayer $1H$-$\mathrm{MoS}_2$ (3D-periodic $c = 22.0\text{ \AA}$) for optical and acoustic branches against five commensurate $4\times 4\times 1$ DFPT points (EPC error $1.28\%$; dotted and dash-dotted blue lines show optical and acoustic rigid-ion controls).
  \textbf{e}, Relativistic hole-doped $1H$-$\mathrm{MoS}_2$ phonon linewidth parity ($E_{\mathrm{F}} = E_{\mathrm{VBM}} - 0.15\text{ eV}$); inset shows the $A_1'$ breathing-mode modulation of $K$-valley valence and conduction spin--orbit splittings normalized to DFPT.
  \textbf{f}, Relativistic $1H$-$\mathrm{MoS}_2$ Eliashberg spectral function $\alpha^2 F(\omega)$ and total coupling constant $\lambda$.}
  \label{fig:epc}
\end{figure*}

\section{Discussion}\label{sec:discussion}

Choosing the continuous single-point Kohn--Sham potential as the target of equivariant learning shifts electronic-structure surrogates from fitting basis-locked matrices to parameterizing the generating one-body operator itself. Anchoring a smooth, translation-covariant scalar field strictly on atomic centers unifies three properties ordinarily pursued through separate constraints. Bounded multiplicative projection prevents overlap-conditioning amplification across multi-tier orbital hierarchies, shared-potential sampling correlates errors across bases and collapsing moir\'e manifolds, and moving-frame continuity guarantees exact translational Ward identities alongside linear-scaling lattice dynamics. Together with our diagnosis of the equilibrium tensor-normalization near-singularity in high-symmetry crystals, these results show how respecting continuum operator structure governs both static spectral fidelity and physical differentiability.

This single-point formulation also defines clear physical boundaries that chart its natural extensions. Here we treat nonmagnetic scalar and fully relativistic Kohn--Sham theory with material-specific models under fixed semi-local functionals and norm-conserving pseudopotentials, inheriting the exchange--correlation accuracy of the underlying reference theory. Collinear and noncollinear magnetism introduce an axial-vector exchange--correlation magnetic field $\bvec B_{\mathrm{xc}}(\bvec r)$ alongside the natural-parity scalar potential $V_{\mathrm{eff}}(\bvec r)$, where equivariant representations naturally incorporate pseudovector parity channels. Likewise, hybrid functionals and many-body $GW$ self-energies require two-center nonlocal exchange or dynamically screened operators beyond a strictly one-center local field. In polar two-dimensional crystals, long-wavelength non-analytic Fr\"ohlich coupling of longitudinal optical phonons further requires explicit macroscopic Born effective charges and dielectric screening beyond finite-supercell Bloch folding, and capturing free-carrier Lindhard screening or $|\bvec q| = 2k_{\mathrm{F}}$ Kohn anomalies in metals requires training directly on self-consistent metallic potentials rather than rigid-band insulator derivatives. Finally, systematic cross-representation benchmarks against grid-based and projector-augmented-wave potential surrogates remain an important direction for future multi-element studies.

Decoupling equivariant inference from electronic basis sets positions continuous potential operators as a unified bridge between machine-learned interatomic potentials and quantitative quantum observables. Because a single trained model interfaces directly with plane waves, multi-tier atomic orbitals, relativistic spinors, and analytic lattice perturbations, the same framework lays a foundation for transferable multi-element potential models, large-scale spectroscopy of twisted quantum materials, and finite-temperature electron--phonon transport at experimental scales.

\section{Methods}\label{sec:methods}

\subsection{Neutral-atom reference Hamiltonian}\label{sec:methods_hatom}

For each chemical species $s$ (in Hartree atomic units throughout, with reciprocal cutoffs quoted in Rydberg units), the local ionic pseudopotential $V_{\mathrm{loc},s}^{\mathrm{pp}}(r)$, scalar or fully relativistic ($j = l \pm 1/2$) Kleinman--Bylander nonlocal projectors~\cite{Kleinman1982KB,Hamann2013ONCV}, radial valence charge $\varrho_s(r) = 4\pi r^2 \rho_s^{\mathrm{at}}(r)$, and optional nonlinear core density are taken from norm-conserving pseudopotential tables. Any non-vanishing outer tail of $\varrho_s(r)$ is continued exponentially from its outer asymptotic decay rate and normalized to the ionic valence charge $Z_{\mathrm{val},s}$. Defining the outer cumulative integrals $Q_{\mathrm{out},s}(r) = \int_r^\infty \varrho_s(r')\,\dd r'$ and $I_{\mathrm{out},s}(r) = \int_r^\infty [\varrho_s(r')/r']\,\dd r'$, the screened neutral ionic-plus-Hartree radial potential
\begin{equation}
  \begin{aligned}
  V_{\mathrm{ion+H},s}^{\mathrm{at}}(r)
  &= V_{\mathrm{loc},s}^{\mathrm{pp}}(r) + \frac{Z_{\mathrm{val},s}}{r} \\
  &\quad + \frac{Z_{\mathrm{val},s}}{Q_{\mathrm{out},s}(0)} \\
  &\qquad \times \left(I_{\mathrm{out},s}(r) - \frac{Q_{\mathrm{out},s}(r)}{r}\right)
  \end{aligned}
  \label{eq:neutral_atom}
\end{equation}
cancels the $\pm Z_{\mathrm{val},s}/r$ Coulomb tails identically outside each isolated atom prior to periodic lattice summation.

To match plane-wave density cutoffs without near-nuclear Fourier aliasing, both $V_{\mathrm{ion+H},s}^{\mathrm{at}}(r)$ and $\rho_s^{\mathrm{at}}(r)$ are band-limited via one-dimensional spherical-Bessel transforms at $|\bvec G|^2 \le E_{\mathrm{cut}}^{\rho}$ in Rydberg units and smoothly tapered beyond the atomic support with a $C^2$ quintic window. Superposing these atomic contributions across periodic lattice images yields the neutral-atom reference density and local reference potential,
\begin{equation}
  \begin{aligned}
  V_{\mathrm{neutral}}(\bvec r)
  &= \sum_K V_{\mathrm{ion+H},s(K)}^{\mathrm{at}}(|\bvec r - \bvec R_K|) \\
  &\quad + V_{\mathrm{xc}}\!\left[\rho_{\mathrm{neutral}}\right](\bvec r), \\
  \rho_{\mathrm{neutral}}^{\mathrm{val}}(\bvec r)
  &= \sum_K \rho_{s(K)}^{\mathrm{at}}(|\bvec r - \bvec R_K|),
  \end{aligned}
  \label{eq:vatom_periodic}
\end{equation}
where real-space sums over $K$ run over all periodic atomic images, and $V_{\mathrm{xc}}[\rho_{\mathrm{neutral}}]$ evaluates the Perdew--Burke--Ernzerhof (PBE) exchange--correlation potential~\cite{Perdew1996PBE} on $\rho_{\mathrm{neutral}}(\bvec r) = \rho_{\mathrm{neutral}}^{\mathrm{val}}(\bvec r) + \rho_{\mathrm{core}}(\bvec r)$ including optional superposed nonlinear core charge $\rho_{\mathrm{core}}(\bvec r)$. Because $\hat H_{\mathrm{neutral}}$ depends solely on the norm-conserving pseudopotential, defining $\delta V_{\mathrm{scf}}(\bvec r) = V_{\mathrm{eff}}(\bvec r) - V_{\mathrm{neutral}}(\bvec r)$ keeps both training and plane-wave evaluation independent of any atomic-orbital basis; localized orbitals enter only during downstream basis projection (Supplementary Note~6 and Supplementary Table~S9).

\subsection{Atom-centered multipole potential basis}\label{sec:methods_basis}

DeePTB-V represents the self-consistent potential deformation across periodic lattice vectors $\bvec R$ as an atom-centered real-space multipole expansion plus a global constant gauge $c_0$ and long-range electrostatic field $\delta V_{\mathrm{LR}}(\bvec r)$:
\begin{equation}
  \begin{aligned}
  \delta V_{\mathrm{scf}}(\bvec r)
  &= c_0 + \delta V_{\mathrm{LR}}(\bvec r) \\
  &\quad + \sum_{K=1}^{N_{\mathrm{atom}}} \sum_{\bvec R} \sum_{l=0}^{L_{\max}} \sum_{m=-l}^{l} \sum_{n=1}^{N_r} c_{K,lmn} \\
  &\qquad \times R_{ln}\!\left(|\bvec r - \bvec R_K - \bvec R|\right) \\
  &\qquad \times Y_{lm}\!\left(\widehat{\bvec r - \bvec R_K - \bvec R}\right),
  \end{aligned}
  \label{eq:vscf_expansion}
\end{equation}
where real spherical harmonics $Y_{lm}$ ($0 \le l \le L_{\max}$, natural parity $p = (-1)^l$) pair with compactly supported radial basis functions $R_{ln}(r)$ on $[0, r_c]$, yielding a species-independent natural-parity output dimension $d_{\mathrm{out}} = N_r(L_{\max}+1)^2$. Primitive radial envelopes take the form
\begin{equation}
  \begin{aligned}
  g_{ln}(r)
  &= \left(\frac{r}{\sigma_n}\right)^l \exp\!\left(-\frac{r^2}{\sigma_n^2}\right) \\
  &\quad \times \left(1 - \frac{r^2}{r_c^2}\right)^3 \mathbf{1}_{r < r_c},
  \end{aligned}
  \label{eq:radial_envelope}
\end{equation}
discretized as piecewise-cubic Hermite splines so that radial inner products $\langle f, h\rangle = \int_0^{r_c} f(r)h(r)r^2\,\dd r$ are integrated analytically and orthonormalized within each angular rank $l$ via two-pass modified Gram--Schmidt to satisfy $\langle R_{ln}, R_{ln'}\rangle = \delta_{nn'}$.

Crucially, nonzero-integral $l=0$ radial shells are not merely redundant with the uniform constant $c_0$: any localized $l=0$ shell with nonzero spatial integral contributes genuine finite-$|\bvec G|$ screening variations through its reciprocal transform $\widehat\chi_{00n}(\bvec G) \ne 0$, while solely its $\bvec G = \mathbf{0}$ cell average enters the arbitrary constant gauge $c_0$. Retaining unconstrained nonzero-integral monopole shells allows a single short-range head to resolve inequivalent local electrostatic offsets---such as surface work-function steps, band bending, and stacking-dependent interlayer potentials---across bulk, slab, and twisted bilayer regimes. Moreover, by the spherical-harmonic addition theorem and local overlap bound $M_*$ inside cutoff $r_c$, the size-uniform radial frame constant
\begin{equation}
  C_\chi(r) = \left(\sum_{l=0}^{L_{\max}} \frac{2l+1}{4\pi}\sum_{n=1}^{N_r} R_{ln}(r)^2\right)^{1/2}
  \label{eq:frame_const}
\end{equation}
directly bounds pointwise potential errors in terms of atomic coefficient errors as $\|\Delta V_{\mathrm{SR}}\|_\infty \le M_* \sup_{r \in [0,r_c)} C_\chi(r)\max_K \|\Delta\bvec c_K\|_2$ independently of supercell size $N_{\mathrm{atom}}$ (Supplementary Note~3 and Supplementary Tables~S3,~S9).

\subsection{Equivariant potential network and long-range electrostatics}\label{sec:methods_arch}

DeePTB-V employs a homogeneous pre-norm, translation-invariant, $O(3)$-equivariant potential transformer on the periodic atomic radius graph of cutoff $r_c^{\mathrm{net}}$. Each atom $K$ of species $s(K)$ is initialized from a continuous periodic-table embedding $\bvec z_K = \bvec u_{s(K)} + \mathbf{W}_{\mathrm{chem}}\bvec d_{s(K)}^{\mathrm{chem}} \in \mathbb{R}^{C_0}$ combining a learnable species vector $\bvec u_s$ with normalized periodic-table descriptors $\bvec d_s^{\mathrm{chem}}$ (atomic number, period, group, nominal valence, and single-bond covalent radius~\cite{Pyykko2009Covalent}). This embedding initializes a full-parity node tensor $\mathbf{X}_K^{(0)} = \bigoplus_{l=0}^{L_{\max}} (\mathbf{X}_{K,l,+}^{(0)} \oplus \mathbf{X}_{K,l,-}^{(0)})$ carrying tapered natural-parity ($p = (-1)^l$, widths $C_l$) and unnatural-parity ($p = -(-1)^l$, widths $U_l$) channels, setting $\mathbf{X}_{K,0,+}^{(0)} = \bvec z_K$ and zeroing all remaining sectors. Directed edges $\bvec r_{KJ} = \bvec R_J - \bvec R_K$ are weighted by a $C^2$-continuous quintic cutoff envelope $f_{\mathrm{cut}}(r_{KJ})$ and encoded into shared edge scalars $\bvec e_{KJ} = \mathrm{MLP}_{\mathrm{edge}}([\bvec z_K, \bvec z_J, \bvec B(r_{KJ})])$, where $B_k(r) = \sqrt{2/r_c^{\mathrm{net}}}\,f_{\mathrm{cut}}(r)\sin(\omega_k r)/r$ ($k = 1,\dots,N_B$) are radial spherical-Bessel features with learnable frequencies $\omega_k$, together with a compact full-parity evolving edge stream $\mathbf{E}_{KJ}^{(t)}$ ($0 \le l \le L_{\mathrm{edge}}$) updated in the bond frame. Within every layer and readout, separable sector normalization ($\mathrm{SepNorm}$) normalizes scalar ($0e$) and higher-rank/pseudoscalar tensor sectors independently:
\begin{equation}
  \begin{aligned}
  \tilde x_{0e,c} &= \gamma_{0e,c}\,\frac{x_{0e,c} - \mu_0}{\sqrt{v_0 + \epsilon_{\mathrm{sc}}}} + \beta_{0e,c}, \\
  \tilde x_{(l,p),c,m} &= \gamma_{(l,p),c}\,\frac{x_{(l,p),c,m}}{\sqrt{\|x_{(l,p)}\|_{\mathrm{rms}}^2 + \epsilon_{\mathrm{ten}}}} \; ((l,p) \ne (0, +1)),
  \end{aligned}
  \label{eq:sepnorm}
\end{equation}
where $\mu_0$ and $v_0$ denote the per-atom $0e$ scalar mean and variance. Raising $\epsilon_{\mathrm{ten}}$ to unity preserves exact $O(3)$ equivariance while eliminating near-singular Jacobian amplification on symmetry-forbidden tensor channels in high-symmetry crystals; all production benchmarks across static spectra, topology, moir\'e flat bands, and equilibrium electron--phonon responses (Figs.~2--5) use one unified $\epsilon_{\mathrm{ten}} = 1.0$ model architecture and checkpoint per material (Supplementary Note~4 and Supplementary Tables~S7 and S9).

Across $N_L$ layers ($t = 0,\dots,N_L-1$), each block couples depthwise bond-frame $SO(2)$ message passing~\cite{Passaro2023SO2,Liao2024EquiformerV2} and bond-frame edge-stream updates with an $\mathcal{O}(N_{\mathrm{atom}})$ node-level Clebsch--Gordan interaction~\cite{Batatia2022MACE}. Starting from $\widehat{\mathbf{X}}_K^{(t)} = \mathrm{SepNorm}_1^{(t)}(\mathbf{X}_K^{(t)})$ and value projection $\mathbf{V}_K^{(t)} = \mathrm{IrrepLin}_V^{(t)}(\widehat{\mathbf{X}}_K^{(t)})$, orthogonal Wigner-$D$ matrices $\mathbf{D}(\bvec r_{KJ})$ rotate neighbor states into the bond frame aligned with $\hat{\bvec r}_{KJ}$, mix parity-matched angular ranks diagonally in azimuthal order $m$, combine with the evolving edge tensor $\mathbf{E}_{KJ}^{(t)}$ via residual bond-frame $SO(2)$ updates, and rotate messages back:
\begin{equation}
  \begin{aligned}
  \big(\tilde{\mathbf{M}}_{KJ}^{(t)}\big)_{l,p,m,c}
  &= f_{\mathrm{cut}}(r_{KJ}) \sum_{l'=|m|}^{L_{\max}} W_{KJ,p,|m|,l,l',c}^{(t)} \\
  &\qquad\qquad \times \big(\mathbf{D}(\bvec r_{KJ})\mathbf{V}_J^{(t)}\big)_{l',p,m,c} \\
  &\quad + \big(\mathrm{EdgeProj}^{(t)}(\mathbf{E}_{KJ}^{(t)})\big)_{l,p,m,c}, \\
  \mathbf{Y}_K^{(t)}
  &= \mathbf{X}_K^{(t)} + \bvec\gamma_1^{(t)} \odot \mathrm{IrrepLin}_O^{(t)}\!\Bigg(d_K^{-1/2} \\
  &\qquad\qquad \times \sum_{J \in \mathcal{N}(K)} \mathbf{D}(\bvec r_{KJ})^\top\,\tilde{\mathbf{M}}_{KJ}^{(t)}\Bigg).
  \end{aligned}
  \label{eq:so2_mp}
\end{equation}
Here $d_K = 1 + \sum_{J \in \mathcal{N}(K)} f_{\mathrm{cut}}(r_{KJ})$ normalizes local coordination smoothly across bulk, surface, and vacancy sites, and $\bvec\gamma_1^{(t)}$ is a learnable per-sector residual scale. The message weights $\mathbf{W}_{KJ}^{(t)} = \mathrm{MLP}_{\mathrm{msg}}^{(t)}([\bvec e_{KJ}, \widehat{\mathbf{X}}_{K,0e}^{(t)}, \widehat{\mathbf{X}}_{J,0e}^{(t)}])$ respect reflection planes containing $\hat{\bvec r}_{KJ}$ across both natural and unnatural parities. Next, writing $\widehat{\mathbf{Y}}_K^{(t)} = \mathrm{SepNorm}_2^{(t)}(\mathbf{Y}_K^{(t)})$, $\mathbf{U}_K^{(t)} = \mathrm{IrrepLin}_L^{(t)}(\widehat{\mathbf{Y}}_K^{(t)})$, and $\tilde{\mathbf{U}}_K^{(t)} = \mathrm{IrrepLin}_R^{(t)}(\widehat{\mathbf{Y}}_K^{(t)})$, channel-diagonal parity-conserving couplings ($p_1 p_2 = p$) combine within each atom:
\begin{equation}
  \begin{aligned}
  \big(\mathbf{P}_K^{(t)}\big)_{l,p,m,c}
  &= \sum_{\substack{(l_1,p_1),(l_2,p_2) \\ p_1 p_2 = p}} \theta_{l_1 p_1,l_2 p_2,l p,c}^{(t)} \sum_{m_1,m_2} C_{l_1 m_1, l_2 m_2}^{l m} \\
  &\qquad\qquad \times \big(\mathbf{U}_K^{(t)}\big)_{l_1,p_1,m_1,c}\,\big(\tilde{\mathbf{U}}_K^{(t)}\big)_{l_2,p_2,m_2,c},
  \end{aligned}
  \label{eq:node_cg}
\end{equation}
with Clebsch--Gordan coefficients $C_{l_1 m_1, l_2 m_2}^{l m}$ and learnable path weights $\theta^{(t)}$. Retaining unnatural-parity channels internally enables chiral and non-coplanar three-body couplings ($1o \otimes 1o \to 1e$, $1e \otimes 1e \to 0e, 2e$) before multi-layer atomic-node readouts project $\mathrm{SepNorm}_{\mathrm{rd}}^{(t)}(\mathbf{X}_K^{(t)})$ strictly onto natural-parity ($p = (-1)^l$) multipole coefficients $\bar c_{K,lmn}$, followed by species-indexed calibration $c_{K,00n} = b_{s(K),n} + \xi_{s(K),0,n}\,\bar c_{K,00n}$ and $c_{K,lmn} = \xi_{s(K),l,n}\,\bar c_{K,lmn}$ ($l \ge 1$). Because potential predictions reside strictly on atomic nodes, inference scales as $\mathcal{O}(N_{\mathrm{atom}})$ without pairwise matrix predictors or mesh probe nodes.

To capture electrostatic fields beyond $r_c$ in polar slabs and anisotropic crystals, a charge-conserving multipole head operates on the terminal normalized node state $\widehat{\mathbf{X}}_K^{(N_L)} = \mathrm{SepNorm}_{\mathrm{LR}}(\mathbf{X}_K^{(N_L)})$. Atomic monopoles $q_K$ arise from antisymmetrized net bond charge fluxes $\tilde J_{KJ} := J_{KJ} - J_{JK} = -\tilde J_{JK}$ constructed from directed edge scores $J_{KJ}$ across periodic edges $(K, J)$ in the neighbor set $\mathcal{N}(K)$,
\begin{equation}
  \begin{aligned}
  q_K &= \sum_{J \in \mathcal{N}(K)} \tilde J_{KJ} = \sum_{J \in \mathcal{N}(K)} \left(J_{KJ} - J_{JK}\right), \\
  J_{KJ} &= \frac{f_{\mathrm{cut}}(r_{KJ})}{2\sqrt{\bar N}}\,\big(\zeta_{s(K)}^{\mathrm{q}} + \zeta_{s(J)}^{\mathrm{q}}\big) \\
  &\quad \times \Big[\phi_{\mathrm{flux}}\!\big(\bvec e_{KJ}, \widehat{\mathbf{X}}_{K,0}^{(N_L)}, \widehat{\mathbf{X}}_{J,0}^{(N_L)}\big) \\
  &\qquad\quad + \chi_{s(K)}^{\mathrm{el}} - \chi_{s(J)}^{\mathrm{el}}\Big],
  \end{aligned}
  \label{eq:bond_flux}
\end{equation}
where $\bar N$ is the mean neighbor count and $\zeta_s^{\mathrm{q}}, \chi_s^{\mathrm{el}}$ are learnable species scales and electronegativity offsets; this flux form enforces exact charge neutrality $\sum_{K=1}^{N_{\mathrm{atom}}} q_K \equiv 0$ algebraically for any periodic cell. These monopoles are paired with gated $1o$ equivariant atomic dipoles $\bvec p_K = 2\,\mathrm{sig}(g_{\mathrm{dip}}(\widehat{\mathbf{X}}_{K,0}^{(N_L)}, \bvec z_K))\,\zeta_{s(K)}^{\mathrm{p}}\,\tilde{\bvec p}_K$, combining a scalar gate MLP $g_{\mathrm{dip}}$, learnable species dipole scale $\zeta_s^{\mathrm{p}}$, and linear $1o$ projection $\tilde{\bvec p}_K$. Under $\delta V_{\mathrm{LR}}(\bvec r) = \sum_{\bvec G} \delta V_{\mathrm{LR}}(\bvec G)\,e^{\mathrm{i}\bvec G\cdot\bvec r}$, the reciprocal-space Gaussian Ewald--Hartree potential is evaluated analytically for $\bvec G \ne \mathbf{0}$ (with $\delta V_{\mathrm{LR}}(\mathbf{0}) = 0$) as
\begin{equation}
  \begin{aligned}
  \delta V_{\mathrm{LR}}(\bvec G)
  &= \frac{4\pi}{\Omega}\,\frac{\exp\!\left(-\tfrac{1}{2}\sigma_{\mathrm{LR}}^2 |\bvec G|^2\right)}{|\bvec G|^2 + k_{\mathrm{scr}}^2} \\
  &\quad \times \sum_{K=1}^{N_{\mathrm{atom}}} \big(q_K - \mathrm{i}\,\bvec G\cdot\bvec p_K\big)\,e^{-\mathrm{i}\bvec G\cdot\bvec R_K},
  \end{aligned}
  \label{eq:lr_yukawa}
\end{equation}
where $K$ indexes atoms in the unit cell of volume $\Omega$ and $\sigma_{\mathrm{LR}}$ is the Gaussian smearing width. Production models use bare Coulomb interactions ($k_{\mathrm{scr}} = 0$), so bond-flux neutrality converts the $|\bvec G|^{-2}$ monopole divergence into regular $\mathcal O(|\bvec G|^{-1})$ dipolar asymptotics (Supplementary Note~3 and Supplementary Table~S9).

\subsection{Training objective and optimization}\label{sec:methods_train}

For each training structure, target deformation fields $\delta V_{\mathrm{scf}}^{\mathrm{ref}}(\bvec r_g) = V_{\mathrm{eff}}^{\mathrm{PW}}(\bvec r_g) - V_{\mathrm{neutral}}(\bvec r_g)$ are taken directly from pre-diagonalization plane-wave effective potentials, bypassing cubic eigensolvers during training. Because periodic Kohn--Sham potentials are physically defined only up to an additive constant $c_0$ that shifts all eigenstates uniformly without altering wavefunctions or band gaps, training minimizes a strictly gauge-invariant, weighted zero-mean residual objective:
\begin{equation}
  \begin{aligned}
  \mathcal{L}_V &= \frac{1}{\sum_g \tilde w_g}\sum_g \tilde w_g\,\ell_{\delta_H}\!\left(\Delta_g - \bar\Delta\right), \\
  \bar\Delta &= \frac{\sum_{g'} \tilde w_{g'} \Delta_{g'}}{\sum_{g'} \tilde w_{g'}}, \\
  \tilde w_g &= m_g \big[\max\!\big(\rho_{\mathrm{neutral}}^{\mathrm{val}}(\bvec r_g),\,0\big)\big]^{\alpha_w},
  \end{aligned}
  \label{eq:loss_v}
\end{equation}
where $\Delta_g = \delta V_{\mathrm{scf}}^{\mathrm{pred}}(\bvec r_g) - \delta V_{\mathrm{scf}}^{\mathrm{ref}}(\bvec r_g)$ and $\rho_{\mathrm{neutral}}^{\mathrm{val}}(\bvec r_g)$ is the superposed neutral valence density. For $\delta_H = 0$, we use the squared loss $\ell_0(x) = x^2$. For $\delta_H > 0$, $\ell_{\delta_H}(x)$ equals $x^2$ when $|x| \le \delta_H$ and $\delta_H(2|x|-\delta_H)$ otherwise. Bulk, monolayer, and bilayer ensembles apply binary atomic-support masking ($\alpha_w = 0$, $m_g = \mathbf{1}[\min_K |\bvec r_g - \bvec R_K| < r_c]$) to fit inside the multipole support union, whereas extended topological-insulator slab ensembles use smooth valence-density weighting ($\alpha_w > 0$, $m_g \equiv 1$) to emphasize bonding regions while suppressing low-density vacuum exchange--correlation noise without zeroing out electrostatic sensitivity. Two-dimensional matrix weight blocks are updated with Muon~\cite{Jordan2024Muon} using Newton--Schulz orthogonalized momentum, while scalar biases, embeddings, normalization parameters, and calibration scales are updated with Adam under linear warmup and cosine learning-rate decay (hyperparameters in Supplementary Note~6 and Supplementary Table~S9).

\subsection{Cross-basis projection and sparse eigensolvers}\label{sec:methods_projection}

For plane-wave evaluation under $\delta V_{\mathrm{scf}}(\bvec r) = \sum_{\bvec G} \delta V_{\mathrm{scf}}(\bvec G)\,e^{\mathrm{i}\bvec G\cdot\bvec r}$, Eqs.~\eqref{eq:vscf_expansion} and~\eqref{eq:lr_yukawa} transform analytically into reciprocal-space Fourier coefficients without intermediate spatial resampling:
\begin{equation}
  \begin{aligned}
  \delta V_{\mathrm{scf}}(\bvec G)
  &= c_0\,\delta_{\bvec G,\mathbf{0}} + \delta V_{\mathrm{LR}}(\bvec G) \\
  &\quad + \frac{4\pi}{\Omega}\sum_{K=1}^{N_{\mathrm{atom}}} e^{-\mathrm{i}\bvec G\cdot\bvec R_K} \\
  &\qquad \times \sum_{l=0}^{L_{\max}}(-\mathrm{i})^l\sum_{m=-l}^{l} Y_{lm}(\hat{\bvec G}) \\
  &\qquad \times \sum_{n=1}^{N_r} c_{K,lmn} \\
  &\qquad \times \int_0^{r_c} j_l(|\bvec G|r)\,R_{ln}(r)\,r^2\,\dd r,
  \end{aligned}
  \label{eq:pw_fourier}
\end{equation}
where spherical-Bessel radial integrals $j_l(|\bvec G|r)$ are evaluated via Gauss--Legendre quadrature per spline knot interval; equivalently, $\delta V_{\mathrm{scf}}(\bvec r) + V_{\mathrm{neutral}}(\bvec r)$ can be synthesized on uniform real-space meshes for fixed-potential plane-wave diagonalization.

In localized atomic-orbital evaluation, kinetic ($T$), analytic overlap ($S_{\mathrm{ref}}$), and scalar or two-component spinor Kleinman--Bylander nonlocal ($\hat V_{\mathrm{NL}}^{\mathrm{SR/FR}}$) matrix elements are evaluated analytically between overlapping orbitals $\{\phi_{i\alpha}\}$. Integrating the GGA gradient contribution by parts turns the local potential matrix elements into a bounded weak form free of second density derivatives $\nabla^2\rho_{\mathrm{neutral}}$, while separating $c_0 S_{\mathrm{ref}}$ analytically isolates the arbitrary global constant gauge cleanly from finite-quadrature overlap errors (Supplementary Note~1):
\begin{equation}
  \begin{aligned}
  V_{i\alpha, j\beta}^{\mathrm{loc}}
  &= c_0\,[S_{\mathrm{ref}}]_{i\alpha, j\beta} \\
  &\quad + \sum_g w_g\,\phi_{i\alpha}^*(\bvec r_g)\Big[V_{\mathrm{ion+H}}^{\mathrm{at}}(\bvec r_g) + v_\rho(\bvec r_g) \\
  &\qquad\quad + \delta V_{\mathrm{nc}}(\bvec r_g)\Big]\phi_{j\beta}(\bvec r_g) \\
  &\quad + \sum_g 2 w_g\,v_\sigma(\bvec r_g)\,\nabla\rho_{\mathrm{neutral}}(\bvec r_g) \\
  &\qquad\quad \cdot \nabla\!\big(\phi_{i\alpha}^*(\bvec r_g)\phi_{j\beta}(\bvec r_g)\big),
  \end{aligned}
  \label{eq:ao_weak_form}
\end{equation}
where $V_{\mathrm{ion+H}}^{\mathrm{at}}(\bvec r) = \sum_K V_{\mathrm{ion+H},s(K)}^{\mathrm{at}}(|\bvec r - \bvec R_K|)$, $\delta V_{\mathrm{nc}}(\bvec r) = \delta V_{\mathrm{scf}}(\bvec r) - c_0$, and $v_\rho = \partial e_{\mathrm{xc}}/\partial\rho$, $v_\sigma = \partial e_{\mathrm{xc}}/\partial|\nabla\rho|^2$ denote the GGA exchange--correlation derivatives of $\rho_{\mathrm{neutral}}$. Because every integrand in Eq.~\eqref{eq:ao_weak_form} vanishes outside overlapping orbital supports, evaluating $\{(\bvec r_g, w_g)\}$ via smooth atom-centered Delley--Lebedev quadrature~\cite{Delley1990,Blum2009FHIaims,Lebedev1999} confines integration points strictly to atomic spheres, rendering assembled two-dimensional slab spectra numerically insensitive to vacuum padding for a fixed local potential; periodic uniform fast-Fourier-transform meshes provide complementary contraction in dense three-dimensional crystals and when $\delta V_{\mathrm{LR}}(\bvec G)$ is active.

To compute interior band-edge eigenstates in multi-thousand-atom relativistic supercells ($2N_{\mathrm{ao}}\times 2N_{\mathrm{ao}}$) without dense diagonalization, the generalized eigenproblem $H(\bvec k)\bvec c_n = \varepsilon_n S_{\mathrm{ref}}(\bvec k)\bvec c_n$ is recast around a target energy shift $\varepsilon_0$ via the shift-invert operator
\begin{equation}
  \begin{aligned}
  \big(H(\bvec k) - \varepsilon_0 S_{\mathrm{ref}}(\bvec k)\big)^{-1} &S_{\mathrm{ref}}(\bvec k)\,\bvec c_n \\
  &= \frac{1}{\varepsilon_n - \varepsilon_0}\,\bvec c_n,
  \end{aligned}
  \label{eq:shift_invert}
\end{equation}
mapping interior states nearest $\varepsilon_0$ to dominant extremal modes. Sparse Hermitian indefinite $LDL^\dagger$ factorization of $H(\bvec k) - \varepsilon_0 S_{\mathrm{ref}}(\bvec k)$ provides exact spectral inertia counting below $\varepsilon_0$ and drives thick-restarted $S_{\mathrm{ref}}$-orthogonal block-Lanczos iteration with Rayleigh--Ritz projection. Writing $\bvec w_n = S_{\mathrm{ref}}(\bvec k)\bvec c_n$ and denoting by $\bvec c_{n,K\alpha}, \bvec w_{n,K\alpha} \in \mathbb{C}^2$ the two-component spinor entries of spatial orbital $\alpha$ on atom $K$, atom-resolved state weights $W_{n,K}$ and Pauli spin expectations $\langle\bvec\sigma_n\rangle_K$ follow directly as
\begin{equation}
  \begin{aligned}
  W_{n,K} &= \sum_{\alpha \in K} \mathrm{Re}\!\left(\bvec c_{n,K\alpha}^\dagger \bvec w_{n,K\alpha}\right), \\
  \langle\bvec\sigma_n\rangle_K &= \sum_{\alpha \in K} \mathrm{Re}\!\left(\bvec c_{n,K\alpha}^\dagger \bvec\sigma\,\bvec w_{n,K\alpha}\right).
  \end{aligned}
  \label{eq:spinor_obs}
\end{equation}
For inversion-symmetric topological slabs, degenerate surface states within each Kramers doublet are separated prior to spin projection by diagonalizing the $2\times 2$ atomic-$z$ coordinate operator inside the doublet subspace. Analogously, inside a nearly degenerate moir\'e spin doublet $\{\bvec c_a, \bvec c_b\}$, gauge-invariant spin polarization is obtained by diagonalizing the $2\times 2$ overlap-projected spin matrix $[\Sigma_z]_{ab} = \bvec c_a^\dagger (\sigma_z \otimes S_{\mathrm{ref}}(\bvec k))\bvec c_b$ (solver tolerances and computational details in Supplementary Note~6 and Supplementary Table~S9).

\subsection{Analytic coordinate differentiation and electron--phonon coupling}\label{sec:methods_epc}

Differentiating the atom-centered multipole expansion~\eqref{eq:pw_fourier} with respect to atomic coordinate $R_{I\alpha}$ ($\alpha \in \{x,y,z\}$) separates cleanly into rigid-basis translation and environment-induced coefficient response:
\begin{equation}
  \begin{aligned}
  \partial_{I\alpha} V_{\mathrm{SR}}(\bvec G)
  &= -\mathrm{i} G_\alpha\, V_{\mathrm{SR},I}(\bvec G) \\
  &\quad + \sum_{K,l,m,n} e^{-\mathrm{i}\bvec G\cdot\bvec R_K}\, \\
  &\qquad \times \widehat\chi_{lmn}(\bvec G)\,\partial_{I\alpha} c_{K,lmn},
  \end{aligned}
  \label{eq:v_sr_deriv}
\end{equation}
where $V_{\mathrm{SR},I}(\bvec G)$ denotes the atomic-$I$ multipole contribution and $\widehat\chi_{lmn}(\bvec G)$ absorbs the spherical-Bessel radial transform and spherical-harmonic phase factor, while the Gaussian long-range potential $\delta V_{\mathrm{LR}}(\bvec G)$ in Eq.~\eqref{eq:lr_yukawa} is differentiated analogously against $\bvec R_I$, $q_K$, and $\bvec p_K$.

To differentiate through the equivariant graph network without finite-difference displacements or Euler-angle gimbal lock near polar bonds ($\hat{\bvec r}_e \parallel \pm\hat{\bvec z}$), reverse-mode coordinate differentiation propagates upstream potential adjoint sensitivities through single-block activation recomputation to exact edge-frame Lie-algebra orbital torques:
\begin{equation}
  \begin{aligned}
  \tau_{e,a} &= \sum_{l=1}^{L_{\max}} \operatorname{Tr}\!\left(G_a^{\mathrm{phys}}\,\overline{\mathbf{D}^{(l)}(e)}\,\mathbf{D}^{(l)}(e)^\top\right), \\
  \bar{\bvec r}_e^{\mathrm{rot}} &= \frac{\bvec\tau_e \times \bvec r_e}{\|\bvec r_e\|^2},
  \end{aligned}
  \label{eq:rot_vjp}
\end{equation}
where $G_a^{\mathrm{phys}}$ ($a \in \{x,y,z\}$) are real $SO(3)$ generators. Combined with smooth radial-envelope and bond-flux edge derivatives, a single reverse-mode pass computes all $3N_{\mathrm{atom}}$ atomic derivatives $\partial V_{\mathrm{eff}}(\bvec r)/\partial \bvec R_I$ simultaneously in $\mathcal{O}(N_{\mathrm{atom}})$ runtime. Setting $\epsilon_{\mathrm{ten}} = 1.0$ eliminates equilibrium Jacobian blow-up on symmetry-forbidden $l > 0$ sectors (Supplementary Notes~4--5 and Supplementary Tables~S7--S8). Because the continuous potential depends strictly on relative displacements, rigid translation enforces an exact Ward identity (the acoustic sum rule) across the full Kohn--Sham operator independently of training accuracy:
\begin{equation}
  \sum_{I=1}^{N_{\mathrm{atom}}} \partial_{I\alpha}\hat H^{\mathrm{KS}}
  = -\frac{\mathrm{i}}{\hbar}\bigl[\hat p_\alpha, \hat H^{\mathrm{KS}}\bigr].
  \label{eq:ward_asr}
\end{equation}

For periodic crystals, a single reverse-mode pass on an $N_1 \times N_2 \times N_3$ supercell yields real-space atomic deformation potentials $\partial_{\kappa\alpha,\bvec R} V_{\mathrm{eff}}(\bvec r)$. Folding these responses onto arbitrary phonon wavevectors $\bvec q$ via minimum-image Wigner--Seitz weights $w_{\bvec R}$ defines the lattice-periodic linear potential response $\partial_{\kappa\alpha,\bvec q} v_{\mathrm{eff}}(\bvec r) = \sum_{\bvec R} w_{\bvec R}\,e^{\mathrm{i}\bvec q\cdot(\bvec R + \bvec\tau_\kappa - \bvec r)}\,\partial_{\kappa\alpha,\bvec R} V_{\mathrm{eff}}(\bvec r)$ and the corresponding Bloch-modulated potential derivative $\partial_{\kappa\alpha,\bvec q} V_{\mathrm{eff}}(\bvec r) = e^{\mathrm{i}\bvec q\cdot\bvec r}\,\partial_{\kappa\alpha,\bvec q} v_{\mathrm{eff}}(\bvec r) = \sum_{\bvec R} w_{\bvec R}\,e^{\mathrm{i}\bvec q\cdot(\bvec R + \bvec\tau_\kappa)}\,\partial_{\kappa\alpha,\bvec R} V_{\mathrm{eff}}(\bvec r)$. Projecting the full operator response $\partial_{\kappa\alpha,\bvec q}\hat H^{\mathrm{KS}} = \partial_{\kappa\alpha,\bvec q}(V_{\mathrm{neutral}} + \hat V_{\mathrm{NL}}^{\mathrm{SR/FR}} + \delta V_{\mathrm{scf}})$ onto mass-weighted phonon eigenmodes $e_{\kappa\alpha,\nu}(\bvec q)$ of frequency $\omega_{\bvec q\nu}$ defines the mode-resolved EPC and interband nonadiabatic coupling (NAC) matrix elements\cite{Giustino2017EPI}:
\begin{equation}
  \begin{aligned}
  g_{mn\nu}(\bvec k, \bvec q)
  &= \sum_{\kappa\alpha}\sqrt{\frac{\hbar}{2 M_\kappa \omega_{\bvec q\nu}}}\,e_{\kappa\alpha,\nu}(\bvec q) \\
  &\qquad \times \bigl\langle \psi_{m,\bvec k+\bvec q} \big|\, \partial_{\kappa\alpha,\bvec q}\hat H^{\mathrm{KS}} \,\big| \psi_{n,\bvec k} \bigr\rangle, \\
  d_{mn\nu}(\bvec k, \bvec q)
  &= \frac{\sum_{\kappa\alpha} e_{\kappa\alpha,\nu}(\bvec q)\,\bigl\langle \psi_{m,\bvec k+\bvec q} \big|\, \partial_{\kappa\alpha,\bvec q}\hat H^{\mathrm{KS}} \,\big| \psi_{n,\bvec k} \bigr\rangle}{\varepsilon_{m,\bvec k+\bvec q} - \varepsilon_{n,\bvec k}},
  \end{aligned}
  \label{eq:epc_proj}
\end{equation}
where omitting $\partial_{\kappa\alpha,\bvec q}\delta V_{\mathrm{scf}}$ isolates the unscreened rigid-ion physical control. Across degenerate or nearly degenerate manifolds $A, B$ and branch sets $\mathcal S$, gauge-invariant path dispersions report the per-initial-state RMS coupling $|g_{\mathcal S}(\bvec k,\bvec q)| = \bigl(|A|^{-1}\sum_{\nu\in\mathcal S}\sum_{m\in B,n\in A}|g_{mn\nu}(\bvec k,\bvec q)|^2\bigr)^{1/2}$. Under rigid-band hole doping at Fermi level $E_{\mathrm{F}}$ with Gaussian electronic broadening $\sigma_{\mathrm{el}}$ and spin degeneracy $g_s$ ($2$ scalar, $1$ spinor), full-width at half-maximum phonon linewidths $\Gamma_{\bvec q\nu}$, mode couplings $\lambda_{\bvec q\nu}$, and the Eliashberg spectral function $\alpha^2 F(\omega)$ follow directly as
\begin{equation}
  \begin{aligned}
  \hbar\Gamma_{\bvec q\nu}
  &= 2\pi\hbar\omega_{\bvec q\nu}\,\frac{g_s}{N_{\bvec k}}\sum_{\bvec k,m,n} |g_{mn\nu}(\bvec k,\bvec q)|^2 \\
  &\qquad \times \delta_{\sigma_{\mathrm{el}}}(\varepsilon_{n,\bvec k} - E_{\mathrm{F}})\,\delta_{\sigma_{\mathrm{el}}}(\varepsilon_{m,\bvec k+\bvec q} - E_{\mathrm{F}}), \\
  \alpha^2 F(\omega)
  &= \frac{1}{2 N_{\bvec q}}\sum_{\bvec q\nu} \lambda_{\bvec q\nu}\,\omega_{\bvec q\nu}\,\delta_{\sigma_{\mathrm{ph}}}(\omega - \omega_{\bvec q\nu}),
  \end{aligned}
  \label{eq:epc_eliashberg}
\end{equation}
with $\lambda_{\bvec q\nu} = \hbar\Gamma_{\bvec q\nu} / [2\pi N_{\mathrm{spin}}(E_{\mathrm{F}})(\hbar\omega_{\bvec q\nu})^2]$, per-spin Fermi-level electronic density of states $N_{\mathrm{spin}}(E_{\mathrm{F}}) := \frac{g_s}{2 N_{\bvec k}}\sum_{\bvec k,n}\delta_{\sigma_{\mathrm{el}}}(\varepsilon_{n,\bvec k} - E_{\mathrm{F}})$, total coupling constant $\lambda = N_{\bvec q}^{-1}\sum_{\bvec q\nu}\lambda_{\bvec q\nu}$, and phonon Gaussian width $\sigma_{\mathrm{ph}} = 0.4\text{ THz}$ (Supplementary Note~5 and Supplementary Table~S7).

\subsection{First-principles calculations, datasets, and evaluation}\label{sec:methods_dft}

Reference static electronic structures and frozen-phonon supercell checks are computed with ABACUS~\cite{Li2016ABACUS} (v3.11) using norm-conserving PseudoDojo pseudopotentials~\cite{VanSetten2018PseudoDojo}, the PBE functional~\cite{Perdew1996PBE}, a $100\,\mathrm{Ry}$ plane-wave kinetic cutoff ($400\,\mathrm{Ry}$ density cutoff), and noncollinear two-component spin--orbit coupling with zero magnetic mixing; the $\mathrm{Si}_{216}$ $300\text{ K}$ supercell benchmark runs in spin-unpolarized scalar mode. Downstream AO projections use relativistic PseudoDojo SZP, DZP, and TZDP numerical atomic orbitals~\cite{Lin2024NAO}. Full-Brillouin-zone linear-response DFPT benchmarks (Fig.~5 and Supplementary Table~S7) are computed with Quantum ESPRESSO~\cite{Giannozzi2017QE} (v6.5) under identical PBE functional, $100/400\text{ Ry}$ cutoffs, 3D periodic boundary conditions ($c = 22.0\text{ \AA}$ for monolayer $1H$-$\mathrm{MoS}_2$), and identical PseudoDojo norm-conserving pseudopotentials (scalar-averaged Si on $4\times 4\times 4$ $\bvec q$ and $12\times 12\times 12$ $\bvec k$ grids; fully relativistic spin--orbit $1H$-$\mathrm{MoS}_2$ on $4\times 4\times 1$ $\bvec q$ and $16\times 16\times 1$ $\bvec k$ grids). To isolate the learned self-consistent screening response $\partial_{\kappa\alpha,\bvec q}\delta V_{\mathrm{scf}}$ strictly, DFPT, single-pass equilibrium DeePTB-V supercells ($4\times 4\times 4$ 128-atom Si and $4\times 4\times 1$ 48-atom $1H$-$\mathrm{MoS}_2$), and the unscreened rigid-ion control share identical Quantum ESPRESSO ground-state wavefunctions, phonon frequencies and eigenvectors, and analytic nonlocal projector derivatives $\partial_{\kappa\alpha,\bvec q}\hat V_{\mathrm{NL}}^{\mathrm{SR/FR}}$.

Models train exclusively on compact supercells: compact bulk and elongated silicon cells up to $64$ atoms (alongside equal-budget $\mathrm{Si}_{32}$ learning-curve subsets), bulk strained cells plus compact equilibrium and strained $3\text{--}4\text{ QL}$ $\mathrm{Bi}_2\mathrm{Se}_3$ slabs (strictly excluding $-5.0\%$ strain and $\ge 5\text{ QL}$ thicknesses), and $1{:}1$-weighted monolayer plus small untwisted bilayer $\mathrm{MoS}_2$ trajectories, evaluated without retraining on $300\text{ K}$ $\mathrm{Si}_{216}$, $1\text{--}10\text{ QL}$ $\mathrm{Bi}_2\mathrm{Se}_3$ slabs, and DPA-3.1~\cite{Zhang2025DPA3} + PBE-D3(BJ)~\cite{Grimme2011D3BJ} relaxed commensurate $\mathrm{t\text{-}MoS}_2$ moir\'e supercells up to 2,382 atoms (exact compositions in Supplementary Note~6 and Supplementary Tables~S4--S6,~S9). Bulk $\mathrm{Bi}_2\mathrm{Se}_3$ topology is classified via the Fu--Kane parity invariant $(-1)^{\nu_0} = \prod_{i=1}^{8}\prod_{m=1}^{N_{\mathrm{occ}}/2} \xi_{2m}(\Lambda_i)$~\cite{Fu2007Z2} and signed $\Gamma$ mass $m_\Gamma(\epsilon) = E_{\Gamma,+}(\epsilon) - E_{\Gamma,-}(\epsilon)$, while slab spin--momentum locking measures $(\hat{\bvec k}\times\langle\bvec\sigma\rangle)_z/|\langle\bvec\sigma_{xy}\rangle|$ after top/bottom surface separation. Global energy-reference shifts are removed via occupied-mean or valence-band-maximum alignment, and all hyperparameters, quadrature meshes, diagonalization settings, and single-GPU timings are tabulated in Supplementary Note~6 and Supplementary Tables~S7--S9.

\begin{acknowledgments}
We thank the High-Performance Computing Center at the University of Science and Technology of China for providing computational resources.
\end{acknowledgments}

\bigskip
\noindent\textbf{Data availability}
Reference plane-wave configurations, trained potential checkpoints, and verification summaries generated for this study are archived with the manuscript source and will be made publicly available upon publication.

\bigskip
\noindent\textbf{Code availability}
The DeePTB-V implementation within DeePTB-CUDA will be released as open-source software upon publication.

\bigskip
\noindent\textbf{Author contributions}
Q.G. led and supervised the project. T.X. conceived the study, developed the theoretical framework, implemented the software, performed the numerical experiments, and drafted the manuscript.

\bigskip
\noindent\textbf{Competing interests}
The authors declare no competing interests.

\bibliography{references}

\begin{thebibliography}{45}%
\makeatletter
\providecommand \@ifxundefined [1]{%
 \@ifx{#1\undefined}
}%
\providecommand \@ifnum [1]{%
 \ifnum #1\expandafter \@firstoftwo
 \else \expandafter \@secondoftwo
 \fi
}%
\providecommand \@ifx [1]{%
 \ifx #1\expandafter \@firstoftwo
 \else \expandafter \@secondoftwo
 \fi
}%
\providecommand \natexlab [1]{#1}%
\providecommand \enquote  [1]{``#1''}%
\providecommand \bibnamefont  [1]{#1}%
\providecommand \bibfnamefont [1]{#1}%
\providecommand \citenamefont [1]{#1}%
\providecommand \href@noop [0]{\@secondoftwo}%
\providecommand \href [0]{\begingroup \@sanitize@url \@href}%
\providecommand \@href[1]{\@@startlink{#1}\@@href}%
\providecommand \@@href[1]{\endgroup#1\@@endlink}%
\providecommand \@sanitize@url [0]{\catcode `\\12\catcode `\$12\catcode
  `\&12\catcode `\#12\catcode `\^12\catcode `\_12\catcode `\%12\relax}%
\providecommand \@@startlink[1]{}%
\providecommand \@@endlink[0]{}%
\providecommand \url  [0]{\begingroup\@sanitize@url \@url }%
\providecommand \@url [1]{\endgroup\@href {#1}{\urlprefix }}%
\providecommand \urlprefix  [0]{URL }%
\providecommand \Eprint [0]{\href }%
\providecommand \doibase [0]{https://doi.org/}%
\providecommand \selectlanguage [0]{\@gobble}%
\providecommand \bibinfo  [0]{\@secondoftwo}%
\providecommand \bibfield  [0]{\@secondoftwo}%
\providecommand \translation [1]{[#1]}%
\providecommand \BibitemOpen [0]{}%
\providecommand \bibitemStop [0]{}%
\providecommand \bibitemNoStop [0]{.\EOS\space}%
\providecommand \EOS [0]{\spacefactor3000\relax}%
\providecommand \BibitemShut  [1]{\csname bibitem#1\endcsname}%
\let\auto@bib@innerbib\@empty
\bibitem [{\citenamefont {Kohn}\ and\ \citenamefont {Sham}(1965)}]{Kohn1965}%
  \BibitemOpen
  \bibfield  {author} {\bibinfo {author} {\bibfnamefont {W.}~\bibnamefont
  {Kohn}}\ and\ \bibinfo {author} {\bibfnamefont {L.~J.}\ \bibnamefont
  {Sham}},\ }\bibfield  {title} {\bibinfo {title} {Self-consistent equations
  including exchange and correlation effects},\ }\href
  {https://doi.org/10.1103/PhysRev.140.A1133} {\bibfield  {journal} {\bibinfo
  {journal} {Phys. Rev.}\ }\textbf {\bibinfo {volume} {140}},\ \bibinfo {pages}
  {A1133} (\bibinfo {year} {1965})}\BibitemShut {NoStop}%
\bibitem [{\citenamefont {Baroni}\ \emph {et~al.}(2001)\citenamefont {Baroni},
  \citenamefont {de~Gironcoli}, \citenamefont {Dal~Corso},\ and\ \citenamefont
  {Giannozzi}}]{Baroni2001DFPT}%
  \BibitemOpen
  \bibfield  {author} {\bibinfo {author} {\bibfnamefont {S.}~\bibnamefont
  {Baroni}}, \bibinfo {author} {\bibfnamefont {S.}~\bibnamefont
  {de~Gironcoli}}, \bibinfo {author} {\bibfnamefont {A.}~\bibnamefont
  {Dal~Corso}},\ and\ \bibinfo {author} {\bibfnamefont {P.}~\bibnamefont
  {Giannozzi}},\ }\bibfield  {title} {\bibinfo {title} {Phonons and related
  crystal properties from density-functional perturbation theory},\ }\href
  {https://doi.org/10.1103/RevModPhys.73.515} {\bibfield  {journal} {\bibinfo
  {journal} {Rev. Mod. Phys.}\ }\textbf {\bibinfo {volume} {73}},\ \bibinfo
  {pages} {515} (\bibinfo {year} {2001})}\BibitemShut {NoStop}%
\bibitem [{\citenamefont {Giustino}(2017)}]{Giustino2017EPI}%
  \BibitemOpen
  \bibfield  {author} {\bibinfo {author} {\bibfnamefont {F.}~\bibnamefont
  {Giustino}},\ }\bibfield  {title} {\bibinfo {title} {Electron-phonon
  interactions from first principles},\ }\href
  {https://doi.org/10.1103/RevModPhys.89.015003} {\bibfield  {journal}
  {\bibinfo  {journal} {Rev. Mod. Phys.}\ }\textbf {\bibinfo {volume} {89}},\
  \bibinfo {pages} {015003} (\bibinfo {year} {2017})}\BibitemShut {NoStop}%
\bibitem [{\citenamefont {Kohn}(1996)}]{Kohn1996}%
  \BibitemOpen
  \bibfield  {author} {\bibinfo {author} {\bibfnamefont {W.}~\bibnamefont
  {Kohn}},\ }\bibfield  {title} {\bibinfo {title} {Density functional and
  density matrix method scaling linearly with the number of atoms},\ }\href
  {https://doi.org/10.1103/PhysRevLett.76.3168} {\bibfield  {journal} {\bibinfo
   {journal} {Phys. Rev. Lett.}\ }\textbf {\bibinfo {volume} {76}},\ \bibinfo
  {pages} {3168} (\bibinfo {year} {1996})}\BibitemShut {NoStop}%
\bibitem [{\citenamefont {Prodan}\ and\ \citenamefont
  {Kohn}(2005)}]{Prodan2005}%
  \BibitemOpen
  \bibfield  {author} {\bibinfo {author} {\bibfnamefont {E.}~\bibnamefont
  {Prodan}}\ and\ \bibinfo {author} {\bibfnamefont {W.}~\bibnamefont {Kohn}},\
  }\bibfield  {title} {\bibinfo {title} {Nearsightedness of electronic
  matter},\ }\href {https://doi.org/10.1073/pnas.0505436102} {\bibfield
  {journal} {\bibinfo  {journal} {Proc. Natl. Acad. Sci. U.S.A.}\ }\textbf
  {\bibinfo {volume} {102}},\ \bibinfo {pages} {11635} (\bibinfo {year}
  {2005})}\BibitemShut {NoStop}%
\bibitem [{\citenamefont {Li}\ \emph {et~al.}(2024)\citenamefont {Li},
  \citenamefont {Tang}, \citenamefont {Fu}, \citenamefont {Dong}, \citenamefont
  {Zou}, \citenamefont {Gong}, \citenamefont {Duan},\ and\ \citenamefont
  {Xu}}]{Li2024DeepDFPT}%
  \BibitemOpen
  \bibfield  {author} {\bibinfo {author} {\bibfnamefont {H.}~\bibnamefont
  {Li}}, \bibinfo {author} {\bibfnamefont {Z.}~\bibnamefont {Tang}}, \bibinfo
  {author} {\bibfnamefont {J.}~\bibnamefont {Fu}}, \bibinfo {author}
  {\bibfnamefont {W.-H.}\ \bibnamefont {Dong}}, \bibinfo {author}
  {\bibfnamefont {N.}~\bibnamefont {Zou}}, \bibinfo {author} {\bibfnamefont
  {X.}~\bibnamefont {Gong}}, \bibinfo {author} {\bibfnamefont {W.}~\bibnamefont
  {Duan}},\ and\ \bibinfo {author} {\bibfnamefont {Y.}~\bibnamefont {Xu}},\
  }\bibfield  {title} {\bibinfo {title} {Deep-learning density functional
  perturbation theory},\ }\href
  {https://doi.org/10.1103/PhysRevLett.132.096401} {\bibfield  {journal}
  {\bibinfo  {journal} {Phys. Rev. Lett.}\ }\textbf {\bibinfo {volume} {132}},\
  \bibinfo {pages} {096401} (\bibinfo {year} {2024})}\BibitemShut {NoStop}%
\bibitem [{\citenamefont {Li}\ \emph {et~al.}(2022)\citenamefont {Li},
  \citenamefont {Wang}, \citenamefont {Zou}, \citenamefont {Ye}, \citenamefont
  {Xu}, \citenamefont {Gong}, \citenamefont {Duan},\ and\ \citenamefont
  {Xu}}]{Li2022DeepH}%
  \BibitemOpen
  \bibfield  {author} {\bibinfo {author} {\bibfnamefont {H.}~\bibnamefont
  {Li}}, \bibinfo {author} {\bibfnamefont {Z.}~\bibnamefont {Wang}}, \bibinfo
  {author} {\bibfnamefont {N.}~\bibnamefont {Zou}}, \bibinfo {author}
  {\bibfnamefont {M.}~\bibnamefont {Ye}}, \bibinfo {author} {\bibfnamefont
  {R.}~\bibnamefont {Xu}}, \bibinfo {author} {\bibfnamefont {X.}~\bibnamefont
  {Gong}}, \bibinfo {author} {\bibfnamefont {W.}~\bibnamefont {Duan}},\ and\
  \bibinfo {author} {\bibfnamefont {Y.}~\bibnamefont {Xu}},\ }\bibfield
  {title} {\bibinfo {title} {Deep-learning density functional theory
  {Hamiltonian} for efficient ab initio electronic-structure calculation},\
  }\href {https://doi.org/10.1038/s43588-022-00265-6} {\bibfield  {journal}
  {\bibinfo  {journal} {Nat. Comput. Sci.}\ }\textbf {\bibinfo {volume} {2}},\
  \bibinfo {pages} {367} (\bibinfo {year} {2022})}\BibitemShut {NoStop}%
\bibitem [{\citenamefont {Gong}\ \emph {et~al.}(2023)\citenamefont {Gong},
  \citenamefont {Li}, \citenamefont {Zou}, \citenamefont {Xu}, \citenamefont
  {Duan},\ and\ \citenamefont {Xu}}]{Gong2023DeepHE3}%
  \BibitemOpen
  \bibfield  {author} {\bibinfo {author} {\bibfnamefont {X.}~\bibnamefont
  {Gong}}, \bibinfo {author} {\bibfnamefont {H.}~\bibnamefont {Li}}, \bibinfo
  {author} {\bibfnamefont {N.}~\bibnamefont {Zou}}, \bibinfo {author}
  {\bibfnamefont {R.}~\bibnamefont {Xu}}, \bibinfo {author} {\bibfnamefont
  {W.}~\bibnamefont {Duan}},\ and\ \bibinfo {author} {\bibfnamefont
  {Y.}~\bibnamefont {Xu}},\ }\bibfield  {title} {\bibinfo {title} {General
  framework for {$E(3)$}-equivariant neural network representation of density
  functional theory {Hamiltonian}},\ }\href
  {https://doi.org/10.1038/s41467-023-38468-8} {\bibfield  {journal} {\bibinfo
  {journal} {Nat. Commun.}\ }\textbf {\bibinfo {volume} {14}},\ \bibinfo
  {pages} {2848} (\bibinfo {year} {2023})}\BibitemShut {NoStop}%
\bibitem [{\citenamefont {Wang}\ \emph
  {et~al.}(2024{\natexlab{a}})\citenamefont {Wang}, \citenamefont {Li},
  \citenamefont {Tang}, \citenamefont {Tao}, \citenamefont {Wang},
  \citenamefont {Yuan}, \citenamefont {Chen}, \citenamefont {Duan},\ and\
  \citenamefont {Xu}}]{Wang2024DeepH2}%
  \BibitemOpen
  \bibfield  {author} {\bibinfo {author} {\bibfnamefont {Y.}~\bibnamefont
  {Wang}}, \bibinfo {author} {\bibfnamefont {H.}~\bibnamefont {Li}}, \bibinfo
  {author} {\bibfnamefont {Z.}~\bibnamefont {Tang}}, \bibinfo {author}
  {\bibfnamefont {H.}~\bibnamefont {Tao}}, \bibinfo {author} {\bibfnamefont
  {Y.}~\bibnamefont {Wang}}, \bibinfo {author} {\bibfnamefont {Z.}~\bibnamefont
  {Yuan}}, \bibinfo {author} {\bibfnamefont {Z.}~\bibnamefont {Chen}}, \bibinfo
  {author} {\bibfnamefont {W.}~\bibnamefont {Duan}},\ and\ \bibinfo {author}
  {\bibfnamefont {Y.}~\bibnamefont {Xu}},\ }\bibfield  {title} {\bibinfo
  {title} {{DeepH-2}: Enhancing deep-learning electronic structure via an
  equivariant local-coordinate transformer},\ }\href@noop {} {\bibfield
  {journal} {\bibinfo  {journal} {arXiv preprint arXiv:2401.17015}\ } (\bibinfo
  {year} {2024}{\natexlab{a}})}\BibitemShut {NoStop}%
\bibitem [{\citenamefont {Gu}\ \emph {et~al.}(2024)\citenamefont {Gu},
  \citenamefont {Zhouyin}, \citenamefont {Pandey}, \citenamefont {Zhang},
  \citenamefont {Zhang},\ and\ \citenamefont {E}}]{Gu2024DeePTB}%
  \BibitemOpen
  \bibfield  {author} {\bibinfo {author} {\bibfnamefont {Q.}~\bibnamefont
  {Gu}}, \bibinfo {author} {\bibfnamefont {Z.}~\bibnamefont {Zhouyin}},
  \bibinfo {author} {\bibfnamefont {S.~K.}\ \bibnamefont {Pandey}}, \bibinfo
  {author} {\bibfnamefont {P.}~\bibnamefont {Zhang}}, \bibinfo {author}
  {\bibfnamefont {L.}~\bibnamefont {Zhang}},\ and\ \bibinfo {author}
  {\bibfnamefont {W.}~\bibnamefont {E}},\ }\bibfield  {title} {\bibinfo {title}
  {Deep learning tight-binding approach for large-scale electronic simulations
  at finite temperatures with ab initio accuracy},\ }\href
  {https://doi.org/10.1038/s41467-024-51006-4} {\bibfield  {journal} {\bibinfo
  {journal} {Nat. Commun.}\ }\textbf {\bibinfo {volume} {15}},\ \bibinfo
  {pages} {6772} (\bibinfo {year} {2024})}\BibitemShut {NoStop}%
\bibitem [{\citenamefont {Zhouyin}\ \emph {et~al.}(2024)\citenamefont
  {Zhouyin}, \citenamefont {Gan}, \citenamefont {Pandey}, \citenamefont
  {Zhang},\ and\ \citenamefont {Gu}}]{Zhou2025SLEM}%
  \BibitemOpen
  \bibfield  {author} {\bibinfo {author} {\bibfnamefont {Z.}~\bibnamefont
  {Zhouyin}}, \bibinfo {author} {\bibfnamefont {Z.}~\bibnamefont {Gan}},
  \bibinfo {author} {\bibfnamefont {S.~K.}\ \bibnamefont {Pandey}}, \bibinfo
  {author} {\bibfnamefont {L.}~\bibnamefont {Zhang}},\ and\ \bibinfo {author}
  {\bibfnamefont {Q.}~\bibnamefont {Gu}},\ }\bibfield  {title} {\bibinfo
  {title} {Learning local equivariant representations for quantum operators},\
  }\href@noop {} {\bibfield  {journal} {\bibinfo  {journal} {arXiv preprint
  arXiv:2407.06053v1}\ } (\bibinfo {year} {2024})}\BibitemShut {NoStop}%
\bibitem [{\citenamefont {Zhong}\ \emph {et~al.}(2023)\citenamefont {Zhong},
  \citenamefont {Yu}, \citenamefont {Su}, \citenamefont {Gong},\ and\
  \citenamefont {Xiang}}]{Zhong2023HamGNN}%
  \BibitemOpen
  \bibfield  {author} {\bibinfo {author} {\bibfnamefont {Y.}~\bibnamefont
  {Zhong}}, \bibinfo {author} {\bibfnamefont {H.}~\bibnamefont {Yu}}, \bibinfo
  {author} {\bibfnamefont {M.}~\bibnamefont {Su}}, \bibinfo {author}
  {\bibfnamefont {X.}~\bibnamefont {Gong}},\ and\ \bibinfo {author}
  {\bibfnamefont {H.}~\bibnamefont {Xiang}},\ }\bibfield  {title} {\bibinfo
  {title} {Transferable equivariant graph neural networks for the
  {Hamiltonians} of molecules and solids},\ }\href
  {https://doi.org/10.1038/s41524-023-01130-4} {\bibfield  {journal} {\bibinfo
  {journal} {npj Comput. Mater.}\ }\textbf {\bibinfo {volume} {9}},\ \bibinfo
  {pages} {182} (\bibinfo {year} {2023})}\BibitemShut {NoStop}%
\bibitem [{\citenamefont {Yu}\ \emph {et~al.}(2023)\citenamefont {Yu},
  \citenamefont {Xu}, \citenamefont {Qian}, \citenamefont {Qian},\ and\
  \citenamefont {Ji}}]{Yu2023QHNet}%
  \BibitemOpen
  \bibfield  {author} {\bibinfo {author} {\bibfnamefont {H.}~\bibnamefont
  {Yu}}, \bibinfo {author} {\bibfnamefont {Z.}~\bibnamefont {Xu}}, \bibinfo
  {author} {\bibfnamefont {X.}~\bibnamefont {Qian}}, \bibinfo {author}
  {\bibfnamefont {X.}~\bibnamefont {Qian}},\ and\ \bibinfo {author}
  {\bibfnamefont {S.}~\bibnamefont {Ji}},\ }\bibfield  {title} {\bibinfo
  {title} {Efficient and equivariant graph networks for predicting quantum
  {Hamiltonian}},\ }\href@noop {} {\bibfield  {journal} {\bibinfo  {journal}
  {Proc. Mach. Learn. Res.}\ }\textbf {\bibinfo {volume} {202}},\ \bibinfo
  {pages} {40412} (\bibinfo {year} {2023})}\BibitemShut {NoStop}%
\bibitem [{\citenamefont {Wang}\ \emph
  {et~al.}(2024{\natexlab{b}})\citenamefont {Wang}, \citenamefont {Li},
  \citenamefont {Tang}, \citenamefont {Li}, \citenamefont {Yuan}, \citenamefont
  {Tao}, \citenamefont {Zou}, \citenamefont {Bao}, \citenamefont {Liang},
  \citenamefont {Chen} \emph {et~al.}}]{Wang2024UMM}%
  \BibitemOpen
  \bibfield  {author} {\bibinfo {author} {\bibfnamefont {Y.}~\bibnamefont
  {Wang}}, \bibinfo {author} {\bibfnamefont {H.}~\bibnamefont {Li}}, \bibinfo
  {author} {\bibfnamefont {Z.}~\bibnamefont {Tang}}, \bibinfo {author}
  {\bibfnamefont {Y.}~\bibnamefont {Li}}, \bibinfo {author} {\bibfnamefont
  {Z.}~\bibnamefont {Yuan}}, \bibinfo {author} {\bibfnamefont {H.}~\bibnamefont
  {Tao}}, \bibinfo {author} {\bibfnamefont {N.}~\bibnamefont {Zou}}, \bibinfo
  {author} {\bibfnamefont {T.}~\bibnamefont {Bao}}, \bibinfo {author}
  {\bibfnamefont {X.}~\bibnamefont {Liang}}, \bibinfo {author} {\bibfnamefont
  {Z.}~\bibnamefont {Chen}}, \emph {et~al.},\ }\bibfield  {title} {\bibinfo
  {title} {Universal materials model of deep-learning density functional theory
  {Hamiltonian}},\ }\href {https://doi.org/10.1016/j.scib.2024.06.011}
  {\bibfield  {journal} {\bibinfo  {journal} {Sci. Bull.}\ }\textbf {\bibinfo
  {volume} {69}},\ \bibinfo {pages} {2514} (\bibinfo {year}
  {2024}{\natexlab{b}})}\BibitemShut {NoStop}%
\bibitem [{\citenamefont {Gong}\ \emph {et~al.}(2024)\citenamefont {Gong},
  \citenamefont {Louie}, \citenamefont {Duan},\ and\ \citenamefont
  {Xu}}]{Gong2024PW}%
  \BibitemOpen
  \bibfield  {author} {\bibinfo {author} {\bibfnamefont {X.}~\bibnamefont
  {Gong}}, \bibinfo {author} {\bibfnamefont {S.~G.}\ \bibnamefont {Louie}},
  \bibinfo {author} {\bibfnamefont {W.}~\bibnamefont {Duan}},\ and\ \bibinfo
  {author} {\bibfnamefont {Y.}~\bibnamefont {Xu}},\ }\bibfield  {title}
  {\bibinfo {title} {Generalizing deep learning electronic structure
  calculation to the plane-wave basis},\ }\href
  {https://doi.org/10.1038/s43588-024-00701-9} {\bibfield  {journal} {\bibinfo
  {journal} {Nat. Comput. Sci.}\ }\textbf {\bibinfo {volume} {4}},\ \bibinfo
  {pages} {752} (\bibinfo {year} {2024})}\BibitemShut {NoStop}%
\bibitem [{\citenamefont {Li}\ \emph {et~al.}(2016)\citenamefont {Li},
  \citenamefont {Liu}, \citenamefont {Chen}, \citenamefont {Lin}, \citenamefont
  {Ren}, \citenamefont {Lin}, \citenamefont {Yang},\ and\ \citenamefont
  {He}}]{Li2016ABACUS}%
  \BibitemOpen
  \bibfield  {author} {\bibinfo {author} {\bibfnamefont {P.}~\bibnamefont
  {Li}}, \bibinfo {author} {\bibfnamefont {X.}~\bibnamefont {Liu}}, \bibinfo
  {author} {\bibfnamefont {M.}~\bibnamefont {Chen}}, \bibinfo {author}
  {\bibfnamefont {P.}~\bibnamefont {Lin}}, \bibinfo {author} {\bibfnamefont
  {X.}~\bibnamefont {Ren}}, \bibinfo {author} {\bibfnamefont {L.}~\bibnamefont
  {Lin}}, \bibinfo {author} {\bibfnamefont {C.}~\bibnamefont {Yang}},\ and\
  \bibinfo {author} {\bibfnamefont {L.}~\bibnamefont {He}},\ }\bibfield
  {title} {\bibinfo {title} {Large-scale ab initio simulations based on
  systematically improvable atomic basis},\ }\href
  {https://doi.org/10.1016/j.commatsci.2015.07.004} {\bibfield  {journal}
  {\bibinfo  {journal} {Comput. Mater. Sci.}\ }\textbf {\bibinfo {volume}
  {112}},\ \bibinfo {pages} {503} (\bibinfo {year} {2016})}\BibitemShut
  {NoStop}%
\bibitem [{\citenamefont {Lin}\ \emph {et~al.}(2021)\citenamefont {Lin},
  \citenamefont {Ren},\ and\ \citenamefont {He}}]{Lin2024NAO}%
  \BibitemOpen
  \bibfield  {author} {\bibinfo {author} {\bibfnamefont {P.}~\bibnamefont
  {Lin}}, \bibinfo {author} {\bibfnamefont {X.}~\bibnamefont {Ren}},\ and\
  \bibinfo {author} {\bibfnamefont {L.}~\bibnamefont {He}},\ }\bibfield
  {title} {\bibinfo {title} {Strategy for constructing compact numerical atomic
  orbital basis sets by incorporating the gradients of reference
  wavefunctions},\ }\href {https://doi.org/10.1103/PhysRevB.103.235131}
  {\bibfield  {journal} {\bibinfo  {journal} {Phys. Rev. B}\ }\textbf {\bibinfo
  {volume} {103}},\ \bibinfo {pages} {235131} (\bibinfo {year}
  {2021})}\BibitemShut {NoStop}%
\bibitem [{\citenamefont {Grisafi}\ \emph {et~al.}(2019)\citenamefont
  {Grisafi}, \citenamefont {Fabrizio}, \citenamefont {Meyer}, \citenamefont
  {Wilkins}, \citenamefont {Corminboeuf},\ and\ \citenamefont
  {Ceriotti}}]{Grisafi2019SALTED}%
  \BibitemOpen
  \bibfield  {author} {\bibinfo {author} {\bibfnamefont {A.}~\bibnamefont
  {Grisafi}}, \bibinfo {author} {\bibfnamefont {A.}~\bibnamefont {Fabrizio}},
  \bibinfo {author} {\bibfnamefont {B.}~\bibnamefont {Meyer}}, \bibinfo
  {author} {\bibfnamefont {D.~M.}\ \bibnamefont {Wilkins}}, \bibinfo {author}
  {\bibfnamefont {C.}~\bibnamefont {Corminboeuf}},\ and\ \bibinfo {author}
  {\bibfnamefont {M.}~\bibnamefont {Ceriotti}},\ }\bibfield  {title} {\bibinfo
  {title} {Transferable machine-learning model of the electron density},\
  }\href {https://doi.org/10.1021/acscentsci.8b00551} {\bibfield  {journal}
  {\bibinfo  {journal} {ACS Cent. Sci.}\ }\textbf {\bibinfo {volume} {5}},\
  \bibinfo {pages} {57} (\bibinfo {year} {2019})}\BibitemShut {NoStop}%
\bibitem [{\citenamefont {Lewis}\ \emph {et~al.}(2021)\citenamefont {Lewis},
  \citenamefont {Grisafi}, \citenamefont {Ceriotti},\ and\ \citenamefont
  {Rossi}}]{Lewis2021SALTED}%
  \BibitemOpen
  \bibfield  {author} {\bibinfo {author} {\bibfnamefont {A.~M.}\ \bibnamefont
  {Lewis}}, \bibinfo {author} {\bibfnamefont {A.}~\bibnamefont {Grisafi}},
  \bibinfo {author} {\bibfnamefont {M.}~\bibnamefont {Ceriotti}},\ and\
  \bibinfo {author} {\bibfnamefont {M.}~\bibnamefont {Rossi}},\ }\bibfield
  {title} {\bibinfo {title} {Learning electron densities in the condensed
  phase},\ }\href {https://doi.org/10.1021/acs.jctc.1c00576} {\bibfield
  {journal} {\bibinfo  {journal} {J. Chem. Theory Comput.}\ }\textbf {\bibinfo
  {volume} {17}},\ \bibinfo {pages} {7203} (\bibinfo {year}
  {2021})}\BibitemShut {NoStop}%
\bibitem [{\citenamefont {Rackers}\ \emph {et~al.}(2023)\citenamefont
  {Rackers}, \citenamefont {Tecot}, \citenamefont {Geiger},\ and\ \citenamefont
  {Smidt}}]{Rackers2023Density}%
  \BibitemOpen
  \bibfield  {author} {\bibinfo {author} {\bibfnamefont {J.~A.}\ \bibnamefont
  {Rackers}}, \bibinfo {author} {\bibfnamefont {L.}~\bibnamefont {Tecot}},
  \bibinfo {author} {\bibfnamefont {M.}~\bibnamefont {Geiger}},\ and\ \bibinfo
  {author} {\bibfnamefont {T.~E.}\ \bibnamefont {Smidt}},\ }\bibfield  {title}
  {\bibinfo {title} {A recipe for cracking the quantum scaling limit with
  machine learned electron densities},\ }\href
  {https://doi.org/10.1088/2632-2153/acb314} {\bibfield  {journal} {\bibinfo
  {journal} {Mach. Learn.: Sci. Technol.}\ }\textbf {\bibinfo {volume} {4}},\
  \bibinfo {pages} {015027} (\bibinfo {year} {2023})}\BibitemShut {NoStop}%
\bibitem [{\citenamefont {Li}\ \emph {et~al.}(2026)\citenamefont {Li},
  \citenamefont {Xin}, \citenamefont {Yu}, \citenamefont {Zhong}, \citenamefont
  {Hong}, \citenamefont {Gong},\ and\ \citenamefont {Xiang}}]{Li2026EdenGNN}%
  \BibitemOpen
  \bibfield  {author} {\bibinfo {author} {\bibfnamefont {X.}~\bibnamefont
  {Li}}, \bibinfo {author} {\bibfnamefont {Z.}~\bibnamefont {Xin}}, \bibinfo
  {author} {\bibfnamefont {H.}~\bibnamefont {Yu}}, \bibinfo {author}
  {\bibfnamefont {Y.}~\bibnamefont {Zhong}}, \bibinfo {author} {\bibfnamefont
  {L.}~\bibnamefont {Hong}}, \bibinfo {author} {\bibfnamefont {X.}~\bibnamefont
  {Gong}},\ and\ \bibinfo {author} {\bibfnamefont {H.}~\bibnamefont {Xiang}},\
  }\bibfield  {title} {\bibinfo {title} {Efficient equivariant framework for
  universal charge density prediction},\ }\href
  {https://doi.org/10.1038/s42256-026-01326-5} {\bibfield  {journal} {\bibinfo
  {journal} {Nat. Mach. Intell.}\ }\textbf {\bibinfo {volume} {8}},\ \bibinfo
  {pages} {1745} (\bibinfo {year} {2026})}\BibitemShut {NoStop}%
\bibitem [{\citenamefont {J{\o}rgensen}\ and\ \citenamefont
  {Bhowmik}(2022)}]{Jorgensen2022DeepDFT}%
  \BibitemOpen
  \bibfield  {author} {\bibinfo {author} {\bibfnamefont {P.~B.}\ \bibnamefont
  {J{\o}rgensen}}\ and\ \bibinfo {author} {\bibfnamefont {A.}~\bibnamefont
  {Bhowmik}},\ }\bibfield  {title} {\bibinfo {title} {Equivariant graph neural
  networks for fast electron density estimation of molecules, liquids, and
  solids},\ }\href {https://doi.org/10.1038/s41524-022-00863-y} {\bibfield
  {journal} {\bibinfo  {journal} {npj Comput. Mater.}\ }\textbf {\bibinfo
  {volume} {8}},\ \bibinfo {pages} {183} (\bibinfo {year} {2022})}\BibitemShut
  {NoStop}%
\bibitem [{\citenamefont {Yuan}\ \emph {et~al.}(2026)\citenamefont {Yuan},
  \citenamefont {Tang}, \citenamefont {Tao}, \citenamefont {Gong},
  \citenamefont {Chen}, \citenamefont {Wang}, \citenamefont {Li}, \citenamefont
  {Li}, \citenamefont {Xu}, \citenamefont {Sun}, \citenamefont {Zhao},
  \citenamefont {Si}, \citenamefont {Wang}, \citenamefont {Duan},\ and\
  \citenamefont {Xu}}]{Yuan2026DeepHR}%
  \BibitemOpen
  \bibfield  {author} {\bibinfo {author} {\bibfnamefont {Z.}~\bibnamefont
  {Yuan}}, \bibinfo {author} {\bibfnamefont {Z.}~\bibnamefont {Tang}}, \bibinfo
  {author} {\bibfnamefont {H.}~\bibnamefont {Tao}}, \bibinfo {author}
  {\bibfnamefont {X.}~\bibnamefont {Gong}}, \bibinfo {author} {\bibfnamefont
  {Z.}~\bibnamefont {Chen}}, \bibinfo {author} {\bibfnamefont {Y.}~\bibnamefont
  {Wang}}, \bibinfo {author} {\bibfnamefont {H.}~\bibnamefont {Li}}, \bibinfo
  {author} {\bibfnamefont {Y.}~\bibnamefont {Li}}, \bibinfo {author}
  {\bibfnamefont {Z.}~\bibnamefont {Xu}}, \bibinfo {author} {\bibfnamefont
  {M.}~\bibnamefont {Sun}}, \bibinfo {author} {\bibfnamefont {B.}~\bibnamefont
  {Zhao}}, \bibinfo {author} {\bibfnamefont {C.}~\bibnamefont {Si}}, \bibinfo
  {author} {\bibfnamefont {C.}~\bibnamefont {Wang}}, \bibinfo {author}
  {\bibfnamefont {W.}~\bibnamefont {Duan}},\ and\ \bibinfo {author}
  {\bibfnamefont {Y.}~\bibnamefont {Xu}},\ }\bibfield  {title} {\bibinfo
  {title} {Deep-learning density functional theory {Hamiltonian} in real
  space},\ }\href {https://doi.org/10.1103/mbhs-vlby} {\bibfield  {journal}
  {\bibinfo  {journal} {Phys. Rev. Lett.}\ }\textbf {\bibinfo {volume} {137}},\
  \bibinfo {pages} {046401} (\bibinfo {year} {2026})}\BibitemShut {NoStop}%
\bibitem [{\citenamefont {Xia}(2026)}]{Xia2026MLLocP}%
  \BibitemOpen
  \bibfield  {author} {\bibinfo {author} {\bibfnamefont {Y.}~\bibnamefont
  {Xia}},\ }\bibfield  {title} {\bibinfo {title} {Machine learning local
  potentials for accelerated electron-phonon interactions calculations within
  the projector augmented-wave framework},\ }\href@noop {} {\bibfield
  {journal} {\bibinfo  {journal} {arXiv preprint arXiv:2609.01923}\ } (\bibinfo
  {year} {2026})}\BibitemShut {NoStop}%
\bibitem [{\citenamefont {Kleinman}\ and\ \citenamefont
  {Bylander}(1982)}]{Kleinman1982KB}%
  \BibitemOpen
  \bibfield  {author} {\bibinfo {author} {\bibfnamefont {L.}~\bibnamefont
  {Kleinman}}\ and\ \bibinfo {author} {\bibfnamefont {D.~M.}\ \bibnamefont
  {Bylander}},\ }\bibfield  {title} {\bibinfo {title} {Efficacious form for
  model pseudopotentials},\ }\href
  {https://doi.org/10.1103/PhysRevLett.48.1425} {\bibfield  {journal} {\bibinfo
   {journal} {Phys. Rev. Lett.}\ }\textbf {\bibinfo {volume} {48}},\ \bibinfo
  {pages} {1425} (\bibinfo {year} {1982})}\BibitemShut {NoStop}%
\bibitem [{\citenamefont {Hamann}(2013)}]{Hamann2013ONCV}%
  \BibitemOpen
  \bibfield  {author} {\bibinfo {author} {\bibfnamefont {D.~R.}\ \bibnamefont
  {Hamann}},\ }\bibfield  {title} {\bibinfo {title} {Optimized norm-conserving
  {Vanderbilt} pseudopotentials},\ }\href
  {https://doi.org/10.1103/PhysRevB.88.085117} {\bibfield  {journal} {\bibinfo
  {journal} {Phys. Rev. B}\ }\textbf {\bibinfo {volume} {88}},\ \bibinfo
  {pages} {085117} (\bibinfo {year} {2013})}\BibitemShut {NoStop}%
\bibitem [{\citenamefont {van Setten}\ \emph {et~al.}(2018)\citenamefont {van
  Setten}, \citenamefont {Giantomassi}, \citenamefont {Bousquet}, \citenamefont
  {Verstraete}, \citenamefont {Hamann}, \citenamefont {Gonze},\ and\
  \citenamefont {Rignanese}}]{VanSetten2018PseudoDojo}%
  \BibitemOpen
  \bibfield  {author} {\bibinfo {author} {\bibfnamefont {M.~J.}\ \bibnamefont
  {van Setten}}, \bibinfo {author} {\bibfnamefont {M.}~\bibnamefont
  {Giantomassi}}, \bibinfo {author} {\bibfnamefont {{\'E}.}~\bibnamefont
  {Bousquet}}, \bibinfo {author} {\bibfnamefont {M.~J.}\ \bibnamefont
  {Verstraete}}, \bibinfo {author} {\bibfnamefont {D.~R.}\ \bibnamefont
  {Hamann}}, \bibinfo {author} {\bibfnamefont {X.}~\bibnamefont {Gonze}},\ and\
  \bibinfo {author} {\bibfnamefont {G.-M.}\ \bibnamefont {Rignanese}},\
  }\bibfield  {title} {\bibinfo {title} {The {PseudoDojo}: Training and grading
  a 85 element optimized norm-conserving pseudopotential table},\ }\href
  {https://doi.org/10.1016/j.cpc.2018.01.012} {\bibfield  {journal} {\bibinfo
  {journal} {Comput. Phys. Commun.}\ }\textbf {\bibinfo {volume} {226}},\
  \bibinfo {pages} {39} (\bibinfo {year} {2018})}\BibitemShut {NoStop}%
\bibitem [{\citenamefont {Yu}\ \emph {et~al.}(2015)\citenamefont {Yu},
  \citenamefont {Wang},\ and\ \citenamefont {Samworth}}]{Yu2015DavisKahan}%
  \BibitemOpen
  \bibfield  {author} {\bibinfo {author} {\bibfnamefont {Y.}~\bibnamefont
  {Yu}}, \bibinfo {author} {\bibfnamefont {T.}~\bibnamefont {Wang}},\ and\
  \bibinfo {author} {\bibfnamefont {R.~J.}\ \bibnamefont {Samworth}},\
  }\bibfield  {title} {\bibinfo {title} {A useful variant of the {Davis--Kahan}
  theorem for statisticians},\ }\href {https://doi.org/10.1093/biomet/asv008}
  {\bibfield  {journal} {\bibinfo  {journal} {Biometrika}\ }\textbf {\bibinfo
  {volume} {102}},\ \bibinfo {pages} {315} (\bibinfo {year}
  {2015})}\BibitemShut {NoStop}%
\bibitem [{\citenamefont {Zhang}\ \emph {et~al.}(2009)\citenamefont {Zhang},
  \citenamefont {Liu}, \citenamefont {Qi}, \citenamefont {Dai}, \citenamefont
  {Fang},\ and\ \citenamefont {Zhang}}]{Zhang2009Bi2Se3}%
  \BibitemOpen
  \bibfield  {author} {\bibinfo {author} {\bibfnamefont {H.}~\bibnamefont
  {Zhang}}, \bibinfo {author} {\bibfnamefont {C.-X.}\ \bibnamefont {Liu}},
  \bibinfo {author} {\bibfnamefont {X.-L.}\ \bibnamefont {Qi}}, \bibinfo
  {author} {\bibfnamefont {X.}~\bibnamefont {Dai}}, \bibinfo {author}
  {\bibfnamefont {Z.}~\bibnamefont {Fang}},\ and\ \bibinfo {author}
  {\bibfnamefont {S.-C.}\ \bibnamefont {Zhang}},\ }\bibfield  {title} {\bibinfo
  {title} {Topological insulators in {$\mathrm{Bi}_2\mathrm{Se}_3$},
  {$\mathrm{Bi}_2\mathrm{Te}_3$} and {$\mathrm{Sb}_2\mathrm{Te}_3$} with a
  single {Dirac} cone on the surface},\ }\href
  {https://doi.org/10.1038/nphys1270} {\bibfield  {journal} {\bibinfo
  {journal} {Nat. Phys.}\ }\textbf {\bibinfo {volume} {5}},\ \bibinfo {pages}
  {438} (\bibinfo {year} {2009})}\BibitemShut {NoStop}%
\bibitem [{\citenamefont {Fu}\ and\ \citenamefont {Kane}(2007)}]{Fu2007Z2}%
  \BibitemOpen
  \bibfield  {author} {\bibinfo {author} {\bibfnamefont {L.}~\bibnamefont
  {Fu}}\ and\ \bibinfo {author} {\bibfnamefont {C.~L.}\ \bibnamefont {Kane}},\
  }\bibfield  {title} {\bibinfo {title} {Topological insulators with inversion
  symmetry},\ }\href {https://doi.org/10.1103/PhysRevB.76.045302} {\bibfield
  {journal} {\bibinfo  {journal} {Phys. Rev. B}\ }\textbf {\bibinfo {volume}
  {76}},\ \bibinfo {pages} {045302} (\bibinfo {year} {2007})}\BibitemShut
  {NoStop}%
\bibitem [{\citenamefont {Zhang}\ \emph {et~al.}(2010)\citenamefont {Zhang},
  \citenamefont {He}, \citenamefont {Chang}, \citenamefont {Song},
  \citenamefont {Wang}, \citenamefont {Chen}, \citenamefont {Jia},
  \citenamefont {Fang}, \citenamefont {Dai}, \citenamefont {Shan},
  \citenamefont {Shen}, \citenamefont {Niu}, \citenamefont {Qi}, \citenamefont
  {Zhang}, \citenamefont {Ma},\ and\ \citenamefont {Xue}}]{Zhang2010Bi2Se3}%
  \BibitemOpen
  \bibfield  {author} {\bibinfo {author} {\bibfnamefont {Y.}~\bibnamefont
  {Zhang}}, \bibinfo {author} {\bibfnamefont {K.}~\bibnamefont {He}}, \bibinfo
  {author} {\bibfnamefont {C.-Z.}\ \bibnamefont {Chang}}, \bibinfo {author}
  {\bibfnamefont {C.-L.}\ \bibnamefont {Song}}, \bibinfo {author}
  {\bibfnamefont {L.-L.}\ \bibnamefont {Wang}}, \bibinfo {author}
  {\bibfnamefont {X.}~\bibnamefont {Chen}}, \bibinfo {author} {\bibfnamefont
  {J.-F.}\ \bibnamefont {Jia}}, \bibinfo {author} {\bibfnamefont
  {Z.}~\bibnamefont {Fang}}, \bibinfo {author} {\bibfnamefont {X.}~\bibnamefont
  {Dai}}, \bibinfo {author} {\bibfnamefont {W.-Y.}\ \bibnamefont {Shan}},
  \bibinfo {author} {\bibfnamefont {S.-Q.}\ \bibnamefont {Shen}}, \bibinfo
  {author} {\bibfnamefont {Q.}~\bibnamefont {Niu}}, \bibinfo {author}
  {\bibfnamefont {X.-L.}\ \bibnamefont {Qi}}, \bibinfo {author} {\bibfnamefont
  {S.-C.}\ \bibnamefont {Zhang}}, \bibinfo {author} {\bibfnamefont {X.-C.}\
  \bibnamefont {Ma}},\ and\ \bibinfo {author} {\bibfnamefont {Q.-K.}\
  \bibnamefont {Xue}},\ }\bibfield  {title} {\bibinfo {title} {Crossover of the
  three-dimensional topological insulator {$\mathrm{Bi}_2\mathrm{Se}_3$} to the
  two-dimensional limit},\ }\href {https://doi.org/10.1038/nphys1689}
  {\bibfield  {journal} {\bibinfo  {journal} {Nat. Phys.}\ }\textbf {\bibinfo
  {volume} {6}},\ \bibinfo {pages} {584} (\bibinfo {year} {2010})}\BibitemShut
  {NoStop}%
\bibitem [{\citenamefont {Xiao}\ \emph {et~al.}(2012)\citenamefont {Xiao},
  \citenamefont {Liu}, \citenamefont {Feng}, \citenamefont {Xu},\ and\
  \citenamefont {Yao}}]{Xiao2012MoS2}%
  \BibitemOpen
  \bibfield  {author} {\bibinfo {author} {\bibfnamefont {D.}~\bibnamefont
  {Xiao}}, \bibinfo {author} {\bibfnamefont {G.-B.}\ \bibnamefont {Liu}},
  \bibinfo {author} {\bibfnamefont {W.}~\bibnamefont {Feng}}, \bibinfo {author}
  {\bibfnamefont {X.}~\bibnamefont {Xu}},\ and\ \bibinfo {author}
  {\bibfnamefont {W.}~\bibnamefont {Yao}},\ }\bibfield  {title} {\bibinfo
  {title} {Coupled spin and valley physics in monolayers of {$\mathrm{MoS}_2$}
  and other group-{VI} dichalcogenides},\ }\href
  {https://doi.org/10.1103/PhysRevLett.108.196802} {\bibfield  {journal}
  {\bibinfo  {journal} {Phys. Rev. Lett.}\ }\textbf {\bibinfo {volume} {108}},\
  \bibinfo {pages} {196802} (\bibinfo {year} {2012})}\BibitemShut {NoStop}%
\bibitem [{\citenamefont {Naik}\ and\ \citenamefont
  {Jain}(2018)}]{Naik2018Moire}%
  \BibitemOpen
  \bibfield  {author} {\bibinfo {author} {\bibfnamefont {M.~H.}\ \bibnamefont
  {Naik}}\ and\ \bibinfo {author} {\bibfnamefont {M.}~\bibnamefont {Jain}},\
  }\bibfield  {title} {\bibinfo {title} {Ultraflatbands and shear solitons in
  {Moir\'e} patterns of twisted bilayer transition metal dichalcogenides},\
  }\href {https://doi.org/10.1103/PhysRevLett.121.266401} {\bibfield  {journal}
  {\bibinfo  {journal} {Phys. Rev. Lett.}\ }\textbf {\bibinfo {volume} {121}},\
  \bibinfo {pages} {266401} (\bibinfo {year} {2018})}\BibitemShut {NoStop}%
\bibitem [{\citenamefont {Perdew}\ \emph {et~al.}(1996)\citenamefont {Perdew},
  \citenamefont {Burke},\ and\ \citenamefont {Ernzerhof}}]{Perdew1996PBE}%
  \BibitemOpen
  \bibfield  {author} {\bibinfo {author} {\bibfnamefont {J.~P.}\ \bibnamefont
  {Perdew}}, \bibinfo {author} {\bibfnamefont {K.}~\bibnamefont {Burke}},\ and\
  \bibinfo {author} {\bibfnamefont {M.}~\bibnamefont {Ernzerhof}},\ }\bibfield
  {title} {\bibinfo {title} {Generalized gradient approximation made simple},\
  }\href {https://doi.org/10.1103/PhysRevLett.77.3865} {\bibfield  {journal}
  {\bibinfo  {journal} {Phys. Rev. Lett.}\ }\textbf {\bibinfo {volume} {77}},\
  \bibinfo {pages} {3865} (\bibinfo {year} {1996})}\BibitemShut {NoStop}%
\bibitem [{\citenamefont {Pyykk{\"o}}\ and\ \citenamefont
  {Atsumi}(2009)}]{Pyykko2009Covalent}%
  \BibitemOpen
  \bibfield  {author} {\bibinfo {author} {\bibfnamefont {P.}~\bibnamefont
  {Pyykk{\"o}}}\ and\ \bibinfo {author} {\bibfnamefont {M.}~\bibnamefont
  {Atsumi}},\ }\bibfield  {title} {\bibinfo {title} {Molecular single-bond
  covalent radii for elements 1--118},\ }\href
  {https://doi.org/10.1002/chem.200800987} {\bibfield  {journal} {\bibinfo
  {journal} {Chem. Eur. J.}\ }\textbf {\bibinfo {volume} {15}},\ \bibinfo
  {pages} {186} (\bibinfo {year} {2009})}\BibitemShut {NoStop}%
\bibitem [{\citenamefont {Passaro}\ and\ \citenamefont
  {Zitnick}(2023)}]{Passaro2023SO2}%
  \BibitemOpen
  \bibfield  {author} {\bibinfo {author} {\bibfnamefont {S.}~\bibnamefont
  {Passaro}}\ and\ \bibinfo {author} {\bibfnamefont {C.~L.}\ \bibnamefont
  {Zitnick}},\ }\bibfield  {title} {\bibinfo {title} {Reducing {$SO(3)$}
  convolutions to {$SO(2)$} for efficient equivariant {GNNs}},\ }\href@noop {}
  {\bibfield  {journal} {\bibinfo  {journal} {Proc. Mach. Learn. Res.}\
  }\textbf {\bibinfo {volume} {202}},\ \bibinfo {pages} {27420} (\bibinfo
  {year} {2023})}\BibitemShut {NoStop}%
\bibitem [{\citenamefont {Liao}\ \emph {et~al.}(2024)\citenamefont {Liao},
  \citenamefont {Wood}, \citenamefont {Das},\ and\ \citenamefont
  {Smidt}}]{Liao2024EquiformerV2}%
  \BibitemOpen
  \bibfield  {author} {\bibinfo {author} {\bibfnamefont {Y.-L.}\ \bibnamefont
  {Liao}}, \bibinfo {author} {\bibfnamefont {B.}~\bibnamefont {Wood}}, \bibinfo
  {author} {\bibfnamefont {A.}~\bibnamefont {Das}},\ and\ \bibinfo {author}
  {\bibfnamefont {T.}~\bibnamefont {Smidt}},\ }\bibfield  {title} {\bibinfo
  {title} {{EquiformerV2}: Improved equivariant transformer for scaling to
  higher-degree representations},\ }\href@noop {} {\bibfield  {journal}
  {\bibinfo  {journal} {International Conference on Learning Representations
  (ICLR)}\ } (\bibinfo {year} {2024})}\BibitemShut {NoStop}%
\bibitem [{\citenamefont {Batatia}\ \emph {et~al.}(2022)\citenamefont
  {Batatia}, \citenamefont {Kov{\'a}cs}, \citenamefont {Simm}, \citenamefont
  {Ortner},\ and\ \citenamefont {Cs{\'a}nyi}}]{Batatia2022MACE}%
  \BibitemOpen
  \bibfield  {author} {\bibinfo {author} {\bibfnamefont {I.}~\bibnamefont
  {Batatia}}, \bibinfo {author} {\bibfnamefont {D.~P.}\ \bibnamefont
  {Kov{\'a}cs}}, \bibinfo {author} {\bibfnamefont {G.~N.~C.}\ \bibnamefont
  {Simm}}, \bibinfo {author} {\bibfnamefont {C.}~\bibnamefont {Ortner}},\ and\
  \bibinfo {author} {\bibfnamefont {G.}~\bibnamefont {Cs{\'a}nyi}},\ }\bibfield
   {title} {\bibinfo {title} {{MACE}: Higher order equivariant message passing
  neural networks for fast and accurate force fields},\ }\href@noop {}
  {\bibfield  {journal} {\bibinfo  {journal} {Advances in Neural Information
  Processing Systems (NeurIPS)}\ }\textbf {\bibinfo {volume} {35}} (\bibinfo
  {year} {2022})}\BibitemShut {NoStop}%
\bibitem [{\citenamefont {Jordan}\ \emph {et~al.}(2024)\citenamefont {Jordan},
  \citenamefont {Jin}, \citenamefont {Boza}, \citenamefont {You}, \citenamefont
  {Cesista}, \citenamefont {Newhouse},\ and\ \citenamefont
  {Bernstein}}]{Jordan2024Muon}%
  \BibitemOpen
  \bibfield  {author} {\bibinfo {author} {\bibfnamefont {K.}~\bibnamefont
  {Jordan}}, \bibinfo {author} {\bibfnamefont {Y.}~\bibnamefont {Jin}},
  \bibinfo {author} {\bibfnamefont {V.}~\bibnamefont {Boza}}, \bibinfo {author}
  {\bibfnamefont {J.}~\bibnamefont {You}}, \bibinfo {author} {\bibfnamefont
  {F.}~\bibnamefont {Cesista}}, \bibinfo {author} {\bibfnamefont
  {L.}~\bibnamefont {Newhouse}},\ and\ \bibinfo {author} {\bibfnamefont
  {J.}~\bibnamefont {Bernstein}},\ }\href@noop {} {\bibinfo {title} {Muon: An
  optimizer for hidden layers in neural networks}},\ \bibinfo {howpublished}
  {\url{https://kellerjordan.github.io/posts/muon/}} (\bibinfo {year}
  {2024})\BibitemShut {NoStop}%
\bibitem [{\citenamefont {Delley}(1990)}]{Delley1990}%
  \BibitemOpen
  \bibfield  {author} {\bibinfo {author} {\bibfnamefont {B.}~\bibnamefont
  {Delley}},\ }\bibfield  {title} {\bibinfo {title} {An all-electron numerical
  method for solving the local density functional for polyatomic molecules},\
  }\href {https://doi.org/10.1063/1.458452} {\bibfield  {journal} {\bibinfo
  {journal} {J. Chem. Phys.}\ }\textbf {\bibinfo {volume} {92}},\ \bibinfo
  {pages} {508} (\bibinfo {year} {1990})}\BibitemShut {NoStop}%
\bibitem [{\citenamefont {Blum}\ \emph {et~al.}(2009)\citenamefont {Blum},
  \citenamefont {Gehrke}, \citenamefont {Hanke}, \citenamefont {Havu},
  \citenamefont {Havu}, \citenamefont {Ren}, \citenamefont {Reuter},\ and\
  \citenamefont {Scheffler}}]{Blum2009FHIaims}%
  \BibitemOpen
  \bibfield  {author} {\bibinfo {author} {\bibfnamefont {V.}~\bibnamefont
  {Blum}}, \bibinfo {author} {\bibfnamefont {R.}~\bibnamefont {Gehrke}},
  \bibinfo {author} {\bibfnamefont {F.}~\bibnamefont {Hanke}}, \bibinfo
  {author} {\bibfnamefont {P.}~\bibnamefont {Havu}}, \bibinfo {author}
  {\bibfnamefont {V.}~\bibnamefont {Havu}}, \bibinfo {author} {\bibfnamefont
  {X.}~\bibnamefont {Ren}}, \bibinfo {author} {\bibfnamefont {K.}~\bibnamefont
  {Reuter}},\ and\ \bibinfo {author} {\bibfnamefont {M.}~\bibnamefont
  {Scheffler}},\ }\bibfield  {title} {\bibinfo {title} {Ab initio molecular
  simulations with numeric atom-centered orbitals},\ }\href
  {https://doi.org/10.1016/j.cpc.2009.06.022} {\bibfield  {journal} {\bibinfo
  {journal} {Comput. Phys. Commun.}\ }\textbf {\bibinfo {volume} {180}},\
  \bibinfo {pages} {2175} (\bibinfo {year} {2009})}\BibitemShut {NoStop}%
\bibitem [{\citenamefont {Lebedev}\ and\ \citenamefont
  {Laikov}(1999)}]{Lebedev1999}%
  \BibitemOpen
  \bibfield  {author} {\bibinfo {author} {\bibfnamefont {V.~I.}\ \bibnamefont
  {Lebedev}}\ and\ \bibinfo {author} {\bibfnamefont {D.~N.}\ \bibnamefont
  {Laikov}},\ }\bibfield  {title} {\bibinfo {title} {A quadrature formula for
  the sphere of the 131st algebraic order of accuracy},\ }\href@noop {}
  {\bibfield  {journal} {\bibinfo  {journal} {Dokl. Math.}\ }\textbf {\bibinfo
  {volume} {59}},\ \bibinfo {pages} {477} (\bibinfo {year} {1999})}\BibitemShut
  {NoStop}%
\bibitem [{\citenamefont {Giannozzi}\ \emph {et~al.}(2017)\citenamefont
  {Giannozzi}, \citenamefont {Andreussi}, \citenamefont {Brumme}, \citenamefont
  {Bunau}, \citenamefont {Buongiorno~Nardelli}, \citenamefont {Calandra},
  \citenamefont {Car}, \citenamefont {Cavazzoni}, \citenamefont {Ceresoli},
  \citenamefont {Cococcioni} \emph {et~al.}}]{Giannozzi2017QE}%
  \BibitemOpen
  \bibfield  {author} {\bibinfo {author} {\bibfnamefont {P.}~\bibnamefont
  {Giannozzi}}, \bibinfo {author} {\bibfnamefont {O.}~\bibnamefont
  {Andreussi}}, \bibinfo {author} {\bibfnamefont {T.}~\bibnamefont {Brumme}},
  \bibinfo {author} {\bibfnamefont {O.}~\bibnamefont {Bunau}}, \bibinfo
  {author} {\bibfnamefont {M.}~\bibnamefont {Buongiorno~Nardelli}}, \bibinfo
  {author} {\bibfnamefont {M.}~\bibnamefont {Calandra}}, \bibinfo {author}
  {\bibfnamefont {R.}~\bibnamefont {Car}}, \bibinfo {author} {\bibfnamefont
  {C.}~\bibnamefont {Cavazzoni}}, \bibinfo {author} {\bibfnamefont
  {D.}~\bibnamefont {Ceresoli}}, \bibinfo {author} {\bibfnamefont
  {M.}~\bibnamefont {Cococcioni}}, \emph {et~al.},\ }\bibfield  {title}
  {\bibinfo {title} {Advanced capabilities for materials modelling with
  {Quantum ESPRESSO}},\ }\href {https://doi.org/10.1088/1361-648X/aa8f79}
  {\bibfield  {journal} {\bibinfo  {journal} {J. Phys.: Condens. Matter}\
  }\textbf {\bibinfo {volume} {29}},\ \bibinfo {pages} {465901} (\bibinfo
  {year} {2017})}\BibitemShut {NoStop}%
\bibitem [{\citenamefont {Zhang}\ \emph {et~al.}(2025)\citenamefont {Zhang},
  \citenamefont {Peng}, \citenamefont {Cai}, \citenamefont {Li}, \citenamefont
  {Zhou}, \citenamefont {Zeng}, \citenamefont {Guo}, \citenamefont {Zhang},
  \citenamefont {Li}, \citenamefont {Jiang}, \citenamefont {Zhu}, \citenamefont
  {Jia}, \citenamefont {Zhang},\ and\ \citenamefont {Wang}}]{Zhang2025DPA3}%
  \BibitemOpen
  \bibfield  {author} {\bibinfo {author} {\bibfnamefont {D.}~\bibnamefont
  {Zhang}}, \bibinfo {author} {\bibfnamefont {A.}~\bibnamefont {Peng}},
  \bibinfo {author} {\bibfnamefont {C.}~\bibnamefont {Cai}}, \bibinfo {author}
  {\bibfnamefont {W.}~\bibnamefont {Li}}, \bibinfo {author} {\bibfnamefont
  {Y.}~\bibnamefont {Zhou}}, \bibinfo {author} {\bibfnamefont {J.}~\bibnamefont
  {Zeng}}, \bibinfo {author} {\bibfnamefont {M.}~\bibnamefont {Guo}}, \bibinfo
  {author} {\bibfnamefont {C.}~\bibnamefont {Zhang}}, \bibinfo {author}
  {\bibfnamefont {B.}~\bibnamefont {Li}}, \bibinfo {author} {\bibfnamefont
  {H.}~\bibnamefont {Jiang}}, \bibinfo {author} {\bibfnamefont
  {T.}~\bibnamefont {Zhu}}, \bibinfo {author} {\bibfnamefont {W.}~\bibnamefont
  {Jia}}, \bibinfo {author} {\bibfnamefont {L.}~\bibnamefont {Zhang}},\ and\
  \bibinfo {author} {\bibfnamefont {H.}~\bibnamefont {Wang}},\ }\bibfield
  {title} {\bibinfo {title} {A graph neural network for the era of large
  atomistic models},\ }\href@noop {} {\bibfield  {journal} {\bibinfo  {journal}
  {arXiv preprint arXiv:2506.01686}\ } (\bibinfo {year} {2025})}\BibitemShut
  {NoStop}%
\bibitem [{\citenamefont {Grimme}\ \emph {et~al.}(2011)\citenamefont {Grimme},
  \citenamefont {Ehrlich},\ and\ \citenamefont {Goerigk}}]{Grimme2011D3BJ}%
  \BibitemOpen
  \bibfield  {author} {\bibinfo {author} {\bibfnamefont {S.}~\bibnamefont
  {Grimme}}, \bibinfo {author} {\bibfnamefont {S.}~\bibnamefont {Ehrlich}},\
  and\ \bibinfo {author} {\bibfnamefont {L.}~\bibnamefont {Goerigk}},\
  }\bibfield  {title} {\bibinfo {title} {Effect of the damping function in
  dispersion corrected density functional theory},\ }\href
  {https://doi.org/10.1002/jcc.21759} {\bibfield  {journal} {\bibinfo
  {journal} {J. Comput. Chem.}\ }\textbf {\bibinfo {volume} {32}},\ \bibinfo
  {pages} {1456} (\bibinfo {year} {2011})}\BibitemShut {NoStop}%
\end{thebibliography}%

\end{document}